\documentclass[11pt,a4paper]{article}
\usepackage[utf8]{inputenc}
\usepackage[textwidth=126mm,textheight=195mm,centering]{geometry}
\usepackage{amsmath,amssymb,amsthm,graphicx,booktabs}
\usepackage[colorlinks=true,linkcolor=black,citecolor=blue,urlcolor=blue]{hyperref}
\usepackage[numbers,sort&compress]{natbib}
\newtheorem{proposition}{Proposition}
\newcommand{\E}{\mathbb{E}}
\newcommand{\Var}{\operatorname{Var}}

\title{The network structure of multidimensional excellence: Rank aggregation, specialization and versatility}
\author{Carlos Gracia-L\'azaro\\
\small School of Architecture and Technology, Universidad San Jorge, Spain\\
}
\date{}
\begin{document}
\maketitle
\begin{abstract}
Countries may export different products, researchers may
contribute to several scientific fields, and athletes may
compete in different disciplines. In each of these systems,
entities can be ranked across multiple domains whose
populations differ in size and overlap only partially.
Comparing entities that occupy leading positions in a single
ranking with those that perform well across several rankings
poses a natural problem of aggregation.
How does the structure of participation shape the measurement
and distribution of multidimensional excellence?
Although participation in additional domains can increase
individual scores, the concentration of high achievements
among the same individuals can reduce the average score
of the population, even when the distribution of
achievements within each domain remains unchanged.
To study this problem, we represent a collection of rankings
as a weighted bipartite network linking entities to the
domains in which they are ranked. We introduce an index
that rewards additional achievements with geometrically
decreasing weights and allows us to vary the relative
importance of versatility, selectivity and ranking size.
By expressing the index as an integral over a threshold
filtration of the network, we derive its exact conditional
mean and variance under independent rank permutations within
domains. We also obtain an exact expression for the expected
overlap between domains under a microcanonical ensemble
preserving both degree sequences.
As an empirical application, we study three competitive
sports, namely alpine skiing, cycling and swimming, where
the two sets of nodes represent athletes and disciplines.
In 33 of the 34 sex--year strata examined, the observed mean score
was below its expectation under independent within-domain rank permutations. 
The three systems differ substantially in their patterns
of participation. In cycling, the exact microcanonical
expectation illustrates how adding a discipline can
change the expected overlap between two others while
leaving their observed overlap unchanged.
\end{abstract}

\section{Introduction}
The assessment of excellence across multiple activities poses a problem that is simultaneously individual and structural. An individual may achieve the highest possible performance in one activity, compete successfully in several related activities, or exhibit a combination of moderate performances in otherwise distinct domains. These profiles cannot generally be ordered without specifying the relative value attributed to peak achievement and breadth. Moreover, the set of activities available to an individual is not independent of the opportunities, constraints and capabilities underlying participation. A multidimensional ranking should therefore be interpreted in the context of the network of activities from which it emerges.

Competitive sport provides a particularly transparent instance. In cycling, for example, road racing, cyclocross, mountain biking and track events differ in their competitive populations and in the physiological, technical and institutional requirements of participation. The corresponding rankings are ordinarily constructed using discipline-dependent rules, and the number of ranked competitors can differ substantially. Direct addition of federation points is consequently not meaningful without an external calibration. Conversely, counting the number of activities in which an athlete competes disregards performance. Similar problems arise in research, economic production and other settings in which entities are evaluated in partially overlapping domains.

Rank aggregation is a well-established subject. Ordered weighted averaging (OWA) operators assign weights to the ordered values of criteria rather than to their identities \citep{yager1988}. Rank-dependent scoring rules combine positional scoring with such aggregation \citep{goldsmith2014}. In sports, multidimensional measures have been used to construct robust comparisons of Tour de France riders \citep{cherchye2006}. These precedents imply that an ordered or nonlinear sum of rank-derived scores is not, in itself, a new class of aggregation operators. Our concern is instead the joint problem of aggregation over \emph{partially overlapping, heterogeneous-sized rankings}, the interpretation of resulting scores in a bipartite network, and their calibration against structural and performance null models.

Related questions arise in multilayer networks, where
the same individuals may participate in several layers
and their positions across layers may be correlated
\citep{aleta2019}. A complementary literature considers specialization and diversification as network properties. Bipartite interaction networks provide natural representations of ecological specialization \citep{bluthgen2006} and economic capabilities \citep{tacchella2012}. Community detection and statistically validated projections allow the identification of nontrivial patterns in two-mode networks \citep{barber2007,saracco2017}. These methods address interactions or joint participation, but do not by themselves distinguish highly ranked achievements from marginal participation. Here we retain the ordinal performance information on the edges, and use it to develop a filtration of the network indexed by achievement threshold.

Our contributions are threefold. First, we specify a parsimonious
index with explicit and interpretable controls over peak
achievement, versatility and rank normalization.

Second, rather than proposing a new class of aggregation operators,
we exploit the threshold representation of the index to connect
ordered rank aggregation with the statistical mechanics of
bipartite networks. This connection enables the exact derivation
of the individual conditional mean and variance under independent
within-discipline rank permutations, accounting simultaneously
for heterogeneous ranking sizes and individual participation
profiles. In particular, these moments can be obtained without
enumerating all possible permutations or relying on Monte Carlo
estimation.

Third, we derive an exact expression for the expected
overlap between disciplines under a uniform microcanonical
ensemble preserving both degree sequences. Together with
the conditional rank-permutation moments, this result
provides a complementary analytical framework for
separating the structural organization of participation
from the association of achievements. The framework
can be extended to systems with hierarchical disciplines
and repeated observations. A controlled synthetic example illustrates the implementation, followed by an empirical application to three competitive sports—alpine skiing, cycling, and swimming—that highlights distinct participation patterns and structural baselines.

\section{Weighted bipartite representation}
Let $G=(A,D,E)$ be a simple bipartite graph, with individuals $A=\{1,\ldots,n\}$, disciplines $D=\{1,\ldots,m\}$ and edges indicating observed ranked participation within a fixed observation window. Its incidence matrix is $B\in\{0,1\}^{n\times m}$, with entries $B_{ij}=1$ if individual $i$ has a valid rank in discipline $j$. Denote the two sets of degrees by
\begin{equation}
d_i=\sum_{j=1}^m B_{ij},\qquad N_j=\sum_{i=1}^n B_{ij}.
\label{eq:degrees}
\end{equation}
The number $N_j$ is the actual size of the ranking, not the number of individuals in the union of rankings. We exclude empty ranking columns. Under complete coverage, each discipline provides an ordinal position $r_{ij}\in\{1,\ldots,N_j\}$ for every attached individual, with $r=1$ the best position. Ties may be represented by midranks, retaining the observed multiset of rank values in subsequent randomizations.

The absence of an edge is not interpreted as evidence of poor performance. It represents the absence of an observed ranked achievement. Accordingly, the index is a measure of realized excellence, not latent capability. A missing ranking due to an unavailable source is not equivalent to a known absence of participation: the former must be recorded as missing coverage and handled by restricting the analysis or reporting uncertainty. For notational simplicity, we initially assume that all rankings in a defined stratum are fully observed.

We normalize rank positions according to
\begin{equation}
x_{ij}=1-\frac{r_{ij}-1}{N_j},\qquad B_{ij}=1.
\label{eq:percentile}
\end{equation}
The best rank receives unit score and the bottom rank receives $1/N_j$ in an untied ranking. This convention ensures that an observed achievement is positive, while maintaining invariance to monotonic transformations of the original performance scale. It neither implies that all disciplines are equally competitive nor estimates the magnitude of the gap between adjacent competitors.

Introduce the local edge score
\begin{equation}
w_{ij}=\begin{cases}
x_{ij}^{\gamma N_j^\eta},&B_{ij}=1,\\
0,&B_{ij}=0,
\end{cases}
\quad \gamma>0,\quad 0\leq\eta\leq1.
\label{eq:local}
\end{equation}
The exponent $\gamma$ controls selectivity. Larger values emphasize the highest-ranked achievements. The exponent $\eta$ controls how absolute rank and ranking size enter the transformation. At $\eta=0$ the score depends only on the relative position specified by Eq.~\eqref{eq:percentile}. At $\eta=1$, for fixed $r$,
\begin{equation}
\lim_{N\to\infty}\left(1-\frac{r-1}{N}\right)^{\gamma N}
=\exp[-\gamma(r-1)].
\label{eq:limit}
\end{equation}
More generally, at fixed $r$ and large $N$,
$\log w=-\gamma(r-1)N^{\eta-1}+O(N^{\eta-2})$.
Thus $\eta=1$ suppresses the tendency for fixed non-leading ranks to approach unit score as the ranking grows. At fixed relative position, however, increasing $\eta$ penalizes larger rankings. This is a normative choice about what constitutes a high achievement, not an estimate of field strength. All first ranks score one regardless of $N$. An explicit reward for larger competitive populations would require a distinct factor.

The numerical scale of $\gamma$ is not invariant to $\eta$: changing $\eta$ can make the transformation extremely selective. For matched comparisons, a useful equivalent parameterization is
\begin{equation}
w_{ij}=x_{ij}^{\gamma_* (N_j/N_*)^\eta},
\label{eq:reference}
\end{equation}
with a common prespecified reference $N_*>0$ and $\gamma_*=\gamma N_*^\eta$. This is a reparameterization, not a new functional form. For a common reference ranking with fixed $N_*$, the value at a specified rank or percentile is unchanged as $\eta$ varies. We retain Eq.~\eqref{eq:local} as the general definition and report the reference scale whenever parameter comparisons use Eq.~\eqref{eq:reference}.

\section{A geometrically discounted excellence index}
For individual $i$, let $w_{i(0)}\geq w_{i(1)}\geq\cdots\geq w_{i(d_i-1)}$ be the nonzero edge weights in decreasing order. Define
\begin{equation}
\boxed{S_i(\alpha,\gamma,\eta)=
\sum_{k=0}^{d_i-1}\alpha^k w_{i(k)},\qquad 0\leq\alpha<1.}
\label{eq:index}
\end{equation}
An empty sum is zero. When $\alpha=0$, the convention is $\alpha^0=1$, and only the maximum weight contributes. Equivalently, absent edges can be padded with zeros and the sum can run to $m-1$. The baseline $\alpha=1/2,\gamma=1,\eta=0$ gives successive achievements geometrically diminishing weights while retaining the simple rank normalization.

The distinction from an ordinary weighted mean is consequential: the geometric weights are not normalized by an individual's observed degree. A degree-dependent normalization would penalize a champion for recording an additional weaker performance. By using a common scale, we deliberately retain participation breadth as part of realized excellence. If a unit upper bound is desired, the common transformation $(1-\alpha)S_i$ preserves the ranking for fixed $\alpha$; for comparisons across $\alpha$ a finite-$m$ normalization $S_i(1-\alpha)/(1-\alpha^m)$ is also possible.

\begin{proposition}[Basic properties]
For fixed $0\leq\alpha<1$ and local scores in $[0,1]$, the index is invariant to permutations of discipline labels, nondecreasing in every local score, and satisfies
\begin{equation}
w_{i(0)}\leq S_i\leq\frac{1-\alpha^{d_i}}{1-\alpha}
<\frac{1}{1-\alpha}
\label{eq:bounds}
\end{equation}
for nonempty finite profiles and $0<\alpha<1$. Appending a positive score, without changing existing scores, increases $S_i$ strictly for $0<\alpha<1$. For $\alpha=0$, the index equals the maximum.
\end{proposition}
\begin{proof}
The ordered entries are coordinatewise monotone and all coefficients are nonnegative. The upper bound follows from replacing every entry by one. Appending a positive value to the zero-padded vector cannot decrease any order statistic and strictly increases at least one of them. All coefficients are strictly positive if $\alpha>0$. Permutation invariance follows from sorting.
\end{proof}
The append property applies to a fixed set of former scores: it does not assert that the index of an athlete is unaffected by changes in the rankings of others or by revisions to the ranking population.

\begin{proposition}[Diminishing returns and aggregation of disjoint profiles]
\label{prop:submodularity}
On a fixed set of nonnegative scores, $S$ is a monotone submodular set function. For disjoint subsets of achievements $U,V$,
\begin{equation}
\max[S(U),S(V)]\leq S(U\cup V)\leq S(U)+S(V).
\label{eq:subadd}
\end{equation}
\end{proposition}
The proof is given in Section~\ref{sec:filtration}, following Proposition~\ref{prop:filtration}. It formalizes diminishing marginal credit to additional achievements of a given quality. It does not impose a penalty for having diverse achievements.

The limit $\alpha\to1^-$ gives the sum of local scores on a finite profile. For $\gamma\to0^+$ all observed ranks approach one, so the index becomes $(1-\alpha^{d_i})/(1-\alpha)$. For $\gamma\to\infty$, only first ranks contribute (with ties at rank one treated according to the rank convention). The parameters thus interpolate between the valuation of specialization and breadth, and between participation and exceptional positions. The index is nondecreasing in $\alpha$ and nonincreasing in $\gamma$ and $\eta$ for a fixed profile under Eq.~\eqref{eq:local}, though the ordering of individuals can change in either direction.

\subsection{Specialist--generalist crossover}
For a champion in one discipline, $S=1$. A generalist achieving the same local score $z$ in $d$ disciplines has
$S=z(1-\alpha^d)/(1-\alpha)$ and outranks that champion precisely when $z$ exceeds
\begin{equation}
z_c=\frac{1-\alpha}{1-\alpha^d}.
\label{eq:crossover}
\end{equation}
At $\alpha=1/2$, two performances must each exceed $2/3$, and three must each exceed $4/7$. These are transformed local scores, not raw percentiles. Conversely, for $\alpha>0$, a champion with a second positive
achievement always exceeds an otherwise identical
single-discipline champion. The crossover is a value judgment made transparent rather than
an empirically established equivalence of athletic performance.

\subsection{Parameter-independent dominance}

Although the index generally induces parameter-dependent
rankings, some comparisons are invariant under the entire
family of aggregation rules.

For an observed achievement, define the nonnegative rank loss
\begin{equation}
\ell_{ij}=-\log x_{ij}.
\end{equation}
The transformed local score can then be expressed as
\begin{equation}
w_{ij}=\exp(-\gamma N_j^\eta\ell_{ij}).
\end{equation}

\begin{proposition}[Parameter-independent dominance]
Consider two individuals $a$ and $b$, with $d_a\geq d_b$.
Suppose there exists an injective matching $\phi$ from the
achievements of $b$ into those of $a$ such that, for every
achievement $j$ of $b$,
\begin{align}
\ell_{a,\phi(j)} &\leq \ell_{bj},\\
N_{\phi(j)}\ell_{a,\phi(j)} &\leq N_j\ell_{bj}.
\end{align}
Then
\begin{equation}
S_a(\alpha,\gamma,\eta)
\geq S_b(\alpha,\gamma,\eta)
\end{equation}
for every $0\leq\alpha<1$, $\gamma>0$ and $0\leq\eta\leq1$.
\end{proposition}

\begin{proof}
For $0<\eta<1$, observe that
\begin{equation}
N^\eta\ell=\ell^{1-\eta}(N\ell)^\eta.
\end{equation}
The two inequalities therefore imply
$N_{\phi(j)}^\eta\ell_{a,\phi(j)}
\leq N_j^\eta\ell_{bj}$.
The endpoint cases follow directly from the assumptions.
Since the exponential transformation is decreasing in the
rank loss, every matched achievement of $a$ has a local
score at least as large as its counterpart in $b$.
Sorting these scores and padding the shorter profile with
zeros preserves componentwise dominance. The result follows
from the nonnegative geometric aggregation weights.
\end{proof}

This sufficient condition defines a parameter-independent
preorder on individuals, and hence a partial order on the
corresponding equivalence classes of mutually dominating
achievement profiles. It distinguishes comparisons
that follow from the observed achievement profiles themselves
from those that depend on the normative valuation of
specialization, selectivity and ranking size. In empirical
applications, the fraction of comparable pairs and the
set of undominated individuals provide complementary
descriptors of ranking robustness.

\section{Threshold filtration and exact conditional null moments}
\label{sec:filtration}
The index admits a network interpretation beyond its expression as an ordered weighted sum. For $t\in[0,1]$ define a thresholded bipartite graph
\begin{equation}
B_{ij}(t)=B_{ij}\mathbf{1}\{w_{ij}>t\},\qquad
C_i(t)=\sum_j B_{ij}(t).
\label{eq:filtration}
\end{equation}
The family $G(t)$ forms a nested sequence of subgraphs: increasing the threshold progressively removes lower achievements. The degree trajectory $C_i(t)$ describes the breadth of an individual's excellence at every threshold.

\begin{proposition}[Filtration identity]
\label{prop:filtration}
The index can be written as
\begin{equation}
\boxed{S_i=\int_0^1 h_\alpha(C_i(t))\,\mathrm{d}t,
\qquad h_\alpha(c)=\frac{1-\alpha^c}{1-\alpha}.}
\label{eq:integral}
\end{equation}
Here $h_0(0)=0$ and $h_0(c)=1$ for $c>0$.
\end{proposition}
\begin{proof}
Each ordered weight satisfies $w_{i(k)}=\int_0^1\mathbf{1}\{w_{i(k)}>t\}\,\mathrm{d}t$. For each threshold precisely the first $C_i(t)$ terms in the ordered sum contribute. Summing the resulting geometric progression proves the identity.
\end{proof}

\begin{proof}[Proof of Proposition~\ref{prop:submodularity}]
Let $U\subseteq V$ be two sets of achievements and let
$e\notin V$ be an additional achievement of weight $z$.
By Proposition~\ref{prop:filtration}, its marginal
contribution to $U$ is
\begin{equation}
\Delta S(e\mid U)
=S(U\cup\{e\})-S(U)
=\int_0^z \alpha^{C_U(t)}\,\mathrm{d}t,
\label{eq:marginal}
\end{equation}
where $C_U(t)$ denotes the number of achievements in $U$
with weight greater than $t$.
Since $C_U(t)\leq C_V(t)$ for every $t$ and
$0\leq\alpha<1$, we obtain
\begin{equation}
\Delta S(e\mid U)\geq\Delta S(e\mid V)\geq0.
\end{equation}
This establishes submodularity and monotonicity.
For disjoint sets $U$ and $V$, submodularity gives
\[
S(U\cup V)\leq S(U)+S(V)-S(\varnothing)
=S(U)+S(V).
\]
The lower bound follows from monotonicity.
\end{proof}

Mathematically, Eq.~\eqref{eq:integral} is a Choquet integral with the cardinality-based capacity $h_\alpha(|U|)$ (normalized by $h_\alpha(m)$ if necessary); the general OWA--Choquet equivalence is established in the aggregation literature \citep{marichal2000}. Our use of this identity is to link the weighted network filtration to conditional rank-null moments, rather than to claim a new integral representation for OWA operators in general.

Equation~\eqref{eq:integral} supplies a common language for individual and collective outcomes. At each threshold, the network determines both the degrees entering the index and the distribution of shared high-level achievements across disciplines. It therefore permits the comparison of compatibility networks at different levels of excellence without a single arbitrary top-$K$ cut.

\subsection{Conditional rank-permutation ensemble}
Retain the complete observed matrix $B$ and independently permute all ranks within each discipline. This preserves $d_i$, $N_j$, the observed compatibility structure and the marginal distribution of local scores. It removes the association between an individual's identity and its relative performance in each discipline. For an attached individual the probability of exceeding threshold $t$ in discipline $j$ is
\begin{equation}
p_j(t)=\frac{1}{N_j}\sum_{\ell:B_{\ell j}=1}\mathbf{1}\{w_{\ell j}>t\}.
\label{eq:pthreshold}
\end{equation}
For an individual with neighborhood $D_i$, $C_i(t)$ is a sum of independent, generally nonidentical Bernoulli variables. Its probability generating function at $\alpha$ is
\begin{equation}
\E_0[\alpha^{C_i(t)}\mid B]
=\prod_{j\in D_i}[1-(1-\alpha)p_j(t)]\equiv P_i(t).
\end{equation}
By Proposition~\ref{prop:filtration},
\begin{equation}
\boxed{\mu_i\equiv\E_0[S_i\mid B]=
\frac{1}{1-\alpha}\int_0^1[1-P_i(t)]\,\mathrm{d}t.}
\label{eq:exactmean}
\end{equation}
All $p_j$ are step functions determined by the empirical rank multisets, so the integral can be evaluated exactly by summing over the distinct local score levels. The expression remains valid when rank lists include ties.

An analogous expression gives the variance. For $s\leq t$, the two indicators for one discipline are nested. Consequently
\begin{align}
Q_i(s,t)&=\prod_{j\in D_i}[1-(1-\alpha)p_j(s)\nonumber\\
&\qquad-\alpha(1-\alpha)p_j(t)]\\
&=\E_0[\alpha^{C_i(s)+C_i(t)}\mid B].\nonumber
\end{align}
Extending $Q_i$ symmetrically to $s>t$ gives
\begin{equation}
\boxed{\sigma_i^2=\frac{\int_0^1\int_0^1[Q_i(s,t)-P_i(s)P_i(t)]\,\mathrm ds\,\mathrm dt}
{(1-\alpha)^2}.}
\label{eq:exactvar}
\end{equation}
These expressions provide exact individual conditional moments.
However, the scores of different individuals are not independent
under this null ensemble, since ranks are assigned without
replacement within each discipline.

For example, the variance of the population mean
$\overline{S}=n^{-1}\sum_i S_i$ is
\begin{equation}
\operatorname{Var}_0(\overline{S}\mid B)
=
\frac{1}{n^2}
\left[
\sum_i \sigma_i^2+
2\sum_{i<j}
\operatorname{Cov}_0(S_i,S_j\mid B)
\right].
\label{eq:systemvar}
\end{equation}
The individual variances alone are therefore insufficient
to characterize uncertainty at the population level.

For system-level statistics, including population averages,
dispersion measures, degree-conditioned distributions and
correlations between individual indicators, we propose
sampling the joint null distribution by independently
permuting complete ranking columns. Each null realization
produces a complete score vector
$\mathbf{S}^{(b)}=(S_1^{(b)},\ldots,S_n^{(b)})$,
from which the statistic of interest is recomputed.

This procedure preserves the dependence induced by the
assignment of ranks without replacement. Independently
sampling each individual's marginal null distribution would,
in contrast, destroy this dependence and could lead to
incorrect uncertainty estimates.

The exact individual variance can be computed through
the same partition of $[0,1]$ used for the mean, although
the double integral may be costly for large heterogeneous
lists. Joint permutation sampling thus complements, rather
than replaces, the analytical results.

\subsection{Large-ranking limit}
\begin{figure}[!htbp]
\centering\includegraphics[width=\linewidth]{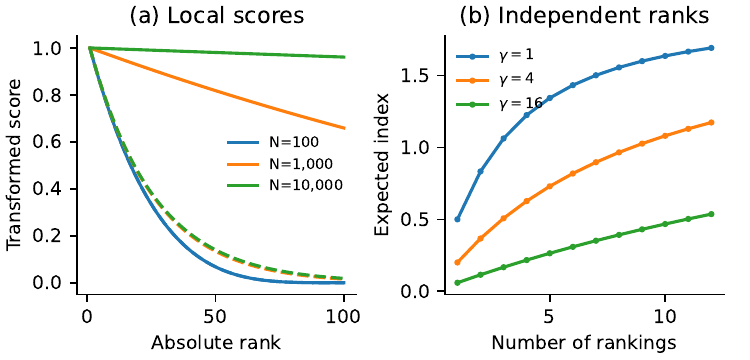}
\caption{(a) Local scores at fixed absolute rank for $\eta=0$ (solid, $\gamma=4$) and $\eta=1$ (dashed, $\gamma=0.04$), matched at $N=100$. (b) Exact continuous-limit expectation, Eq.~\eqref{eq:betamean}, with $\alpha=1/2$ and three selectivity values.}
\par\smallskip\noindent\footnotesize Alt text: Two plots show local score decay with rank and increasing expected index with degree.\label{fig:formalism}
\end{figure}

For independent complete untied rankings whose sizes tend to infinity, at $\eta=0$ the relative scores approach independent $U(0,1)$ variables. For $d$ rankings, the $(k+1)$th largest value is Beta distributed with parameters $(d-k,k+1)$. Hence
\begin{equation}
\E_0 S(d)=\sum_{k=0}^{d-1}\alpha^k
\frac{\Gamma(d+1)\Gamma(d-k+\gamma)}
{\Gamma(d+1+\gamma)\Gamma(d-k)}.
\label{eq:betamean}
\end{equation}
The degree dependence persists even in the absence of correlated performance (Fig.~\ref{fig:formalism}). In particular, at fixed $\alpha<1$ and $\gamma>0$, this expression tends to $1/(1-\alpha)$ as $d\to\infty$: the first finitely many order statistics converge to one, and the remaining geometric tail is uniformly bounded. Thus boundedness alone does not eliminate the advantage of many opportunities.

A complementary score is $Z_i=(S_i-\mu_i)/\sigma_i$ when $\sigma_i>0$. A conditional percentile or permutation tail probability can be reported when the distribution is skewed or discrete. This adjusted statistic must not replace the raw index silently: $S_i$ rewards realized breadth and achievement, whereas $Z_i$ assesses whether the profile is exceptional relative to its observed opportunities. A world champion in a very small ranking may have little variance under the null, and the adjusted statistic may be undefined. Neither measure establishes a causal effect of diversification.

\subsection{Concordance and population-level excellence}
The sum of individual scores does not necessarily increase when rank association becomes stronger. Consider a common population ranked in precisely two disciplines. For any participant,
\begin{equation}
S_i=w_{i1}+w_{i2}-(1-\alpha)\min(w_{i1},w_{i2}).
\label{eq:two}
\end{equation}
The sums of the two marginal weights are invariant to within-discipline permutations. Therefore increasing the sum of shared excellence (the sum of minima) \emph{decreases} aggregate $S$. In this case, perfect positive rank dependence maximizes the sum of minima by the rearrangement inequality, while opposite rank orders minimize it. More generally, the integrand in Eq.~\eqref{eq:integral} is concave in threshold degree: transferring a high-level achievement from an already highly connected individual to an individual with fewer high-level achievements increases total threshold credit. Individual versatility and population-wide distribution of excellence are thus distinct objects. This relationship motivates separate measures of joint achievement and individual rank aggregation rather than interpreting the system-wide mean as a direct measure of cross-discipline complementarity.

\section{Network structure and complementary null ensembles}
\subsection{Participation overlap}
The projection of $B$ onto the discipline layer has entries
\begin{equation}
O_{jk}=\sum_i B_{ij}B_{ik},\qquad j\ne k.
\label{eq:overlap}
\end{equation}
Raw overlap is affected by the sizes of disciplines and by the distribution of individual degrees. We therefore compare it with a binary bipartite ensemble preserving both degree sequences. A canonical alternative is the bipartite configuration model with independent edges and probabilities $\pi_{ij}=a_i b_j/(1+a_i b_j)$, where the expected degrees match the observations \citep{saracco2015,saracco2017}. Under this ensemble $O_{jk}$ follows a Poisson-binomial distribution with summands of probabilities $\pi_{ij}\pi_{ik}$. In the microcanonical alternative, exact row and column sums are preserved, for example by Curveball trades \citep{strona2014}. These two ensembles need not give identical results, especially for sparse or highly heterogeneous graphs.
\subsection{Exact microcanonical expectation of participation overlap}
\label{sec:microcanonical}

Under the uniform microcanonical ensemble, the expected
overlap between two disciplines can be expressed exactly
in terms of the number of binary matrices with prescribed
margins.

Let $\mathbf{d}=(d_1,\ldots,d_n)$ and
$\mathbf{N}=(N_1,\ldots,N_m)$ denote the observed row and
column degree sequences, respectively. Define
\begin{equation}
\Omega(\mathbf{d},\mathbf{N})=
\left|\left\{
B\in\{0,1\}^{n\times m}:
B\mathbf{1}_m=\mathbf{d},\
B^\top\mathbf{1}_n=\mathbf{N}
\right\}\right|,
\label{eq:omega}
\end{equation}
where degree vectors are understood as column vectors
and $\Omega$ is zero for infeasible margins.
Both individuals and disciplines are labelled.

For a subset $A\subseteq D$, let $\mathbf{1}_A$ denote
its incidence vector in the discipline space, and let
$\mathbf{d}_{-i}$ denote the degree sequence obtained by
removing individual $i$.

\begin{proposition}[Exact microcanonical overlap]
\label{prop:microcanonical}
For any feasible degree sequences $\mathbf{d}$ and
$\mathbf{N}$, the expected participation overlap between
two distinct disciplines $j$ and $k$ under the uniform
fixed-margin ensemble is
\begin{equation}
\boxed{
\E_{\mathrm{top}}[O_{jk}]
=
\frac{
\displaystyle\sum_{i=1}^{n}
\sum_{\substack{A\subseteq D\\
|A|=d_i,\ \{j,k\}\subseteq A}}
\Omega(\mathbf{d}_{-i},
       \mathbf{N}-\mathbf{1}_A)
}{
\Omega(\mathbf{d},\mathbf{N})
}.}
\label{eq:microcanonical}
\end{equation}
\end{proposition}

\begin{proof}
By linearity of expectation,
\begin{equation}
\E_{\mathrm{top}}[O_{jk}]
=
\sum_{i=1}^{n}
\Pr_{\mathrm{top}}(B_{ij}=B_{ik}=1).
\end{equation}
Fix individual $i$ and a possible neighbourhood
$A\subseteq D$ of size $d_i$ containing both $j$ and $k$.
Once this neighbourhood is specified, the remaining
incidence matrix has row degrees $\mathbf{d}_{-i}$ and
column degrees $\mathbf{N}-\mathbf{1}_A$.
The number of admissible completions is therefore
$\Omega(\mathbf{d}_{-i},\mathbf{N}-\mathbf{1}_A)$.

Distinct neighbourhoods of the same individual define
disjoint sets of matrices. Summing their cardinalities
and dividing by the total number of admissible matrices
gives the joint inclusion probability for that individual.
Summation over individuals proves the result.
\end{proof}

Individuals with the same degree are exchangeable under
the uniform microcanonical ensemble. Writing
$n_q=|\{i:d_i=q\}|$ and denoting by
$\mathbf{d}^{(-q)}$ the sequence obtained by removing
one occurrence of degree $q$, Eq.~\eqref{eq:microcanonical}
reduces to
\begin{equation}
\E_{\mathrm{top}}[O_{jk}]
=
\frac{
\displaystyle\sum_{\substack{q\geq2\\n_q>0}} n_q
\sum_{\substack{A\subseteq D\\
|A|=q,\ \{j,k\}\subseteq A}}
\Omega(\mathbf{d}^{(-q)},
       \mathbf{N}-\mathbf{1}_A)
}{
\Omega(\mathbf{d},\mathbf{N})
}.
\label{eq:microcanonicalgrouped}
\end{equation}

The expression is valid for arbitrary feasible degree
sequences. Its computational cost depends on the number
of disciplines, the distribution of degrees and the
complexity of counting matrices with prescribed margins.
Recursive counting methods exploiting symmetries among
equal-degree rows can make exact evaluation practical
in suitable regimes \citep{miller2013}.

In particular, individuals of degree one contribute
indirectly through the number of admissible completions,
although they cannot contribute directly to any pairwise
overlap. This distinction is especially relevant in
systems dominated by specialists.

A useful consistency condition follows from the
conservation of the total number of pair incidences.
Every admissible matrix satisfies
\begin{equation}
\sum_{j<k}O_{jk}
=
\sum_{i=1}^{n}\binom{d_i}{2}.
\label{eq:overlapconservation}
\end{equation}
Consequently,
\begin{equation}
\sum_{j<k}\E_{\mathrm{top}}[O_{jk}]
=
\sum_{i=1}^{n}\binom{d_i}{2}.
\label{eq:expectedoverlapconservation}
\end{equation}
The microcanonical ensemble thus redistributes a fixed
total number of pair incidences among discipline pairs.
This constraint induces dependence between projected
overlaps and provides a direct numerical consistency
check.

The exact structural expectation complements the
conditional performance moments derived in
Section~\ref{sec:filtration}. The two ensembles condition
on different information. The structural ensemble fixes
the degree sequences and randomizes participation,
whereas the rank-permutation ensemble fixes the complete
participation network and randomizes achievements.

\subsection{Statistical assessment of structural overlap}
\label{sec:structuralassessment}

The standardized participation overlap is defined as
\begin{equation}
T_{jk}=
\frac{O_{jk}-\E_{\mathrm{top}}[O_{jk}]}
{\sqrt{\Var_{\mathrm{top}}[O_{jk}]}},
\label{eq:overlapz}
\end{equation}
whenever the denominator is positive. Positive and negative
values indicate more and less joint participation than
expected, respectively.

When exact calculation is computationally prohibitive,
the null moments can be estimated by sampling. If Markov
chain methods are used, convergence and autocorrelation
should be assessed for the observables of interest.

Standardized overlaps are descriptive measures.
Statistical inference requires appropriate null tail
probabilities and, when several discipline pairs are
tested, a multiple-testing correction that accounts for
the dependence between tests.

\subsection{Performance association on the fixed network}
\label{sec:performanceassociation}

Joint participation does not necessarily imply that the
same individuals perform well in both disciplines.
Let
\begin{equation}
I_{jk}=\{i:B_{ij}B_{ik}=1\}
\label{eq:commonparticipants}
\end{equation}
denote the set of individuals ranked in both disciplines.
We measure rank concordance within this set using
Spearman's correlation coefficient,
\begin{equation}
\rho_{jk}=\operatorname{cor}_{\mathrm{Spearman}}
(\{r_{ij}\}_{i\in I_{jk}},\{r_{ik}\}_{i\in I_{jk}}).
\label{eq:spearman}
\end{equation}
Spearman correlations are computed by reranking within the common set, and are undefined for constant ranks or insufficient shared participants. They quantify concordance within the selected population, not similarity of the absolute percentile distributions or transferability of ability. An independent rank-permutation test on $B$ assesses whether the observed concordance is atypical given its shared set size and the marginal rank distributions.

To distinguish the overlap of excellent participants from concordance at all ranks, define
\begin{equation}
O_{jk}(t)=\sum_i B_{ij}(t)B_{ik}(t).
\label{eq:thresholdoverlap}
\end{equation}
Under the rank-null ensemble, its expectation is exactly
\begin{equation}
\E_0[O_{jk}(t)\mid B]=O_{jk}p_j(t)p_k(t).
\label{eq:jointnull}
\end{equation}
For two thresholds $s,t$ the corresponding expression is $O_{jk}p_j(s)p_k(t)$. A threshold-integrated excess can be defined by
\begin{align}
L_{jk}&=\int_0^1[O_{jk}(t)-O_{jk}p_j(t)p_k(t)]\,\mathrm dt\nonumber\\
&=\sum_{i\in I_{jk}}\min(w_{ij},w_{ik})
-O_{jk}\int_0^1p_j(t)p_k(t)\,\mathrm dt .
\label{eq:link}
\end{align}
Unlike Spearman correlation, $L_{jk}$ is expressly sensitive to the level of joint achievements, and it has expectation zero under the fixed-topology null. The scale of $L_{jk}$ grows with overlap; for pairwise comparison we propose its permutation-standardized residual (where defined), or division by $O_{jk}$ as an effect-size measure. The use of a common threshold is meaningful only under a common local scoring convention; alternative $\gamma,\eta$ values should be treated as sensitivity analyses.

These statistics distinguish three possibilities: joint participation without performance concordance, performance concordance in a small shared set, and substantial excess joint excellence. A two-layer representation of discipline compatibility can therefore retain validated topological links separately from performance links. The original bipartite incidence matrix remains the primary data object; projected links are not direct interactions between disciplines.

\section{Synthetic demonstration}
To illustrate the approach in a controlled setting, we generate an artificial network with 600 individuals and 12 disciplines partitioned into three groups of four. Each individual is assigned a preferred group uniformly and draws a degree from $\{1,2,3,4,5\}$ with probabilities $(0.24,0.27,0.25,0.16,0.08)$. Disciplines are sampled without replacement, with relative sampling weight seven for disciplines in the preferred group and one otherwise. The synthetic system is deliberately constructed to contain
known structural and performance associations. Its purpose
is therefore not to validate the empirical relevance of the
indicator or to establish its superiority over alternative
measures, but to illustrate the interpretation of its components
under controlled conditions and to verify their numerical
implementation.

Recovering a planted pattern in this setting is a consistency
check, not independent evidence that the same pattern exists
in competitive systems. Empirical validation requires
independent datasets, and a systematic synthetic validation
would additionally require variation in network size, degree
heterogeneity, association strength and the data-generating
mechanism.

For each individual and group we draw an independent standard normal latent variable $u_{ic}$. Within discipline $j$ in group $c(j)$, participants are ordered by the synthetic performance $u_{ic(j)}+0.6\epsilon_{ij}$, where $\epsilon_{ij}$ is independent standard normal noise. This construction creates both participation overlap and concordance within groups, but the two mechanisms are distinct. It is not a physiological model of sport.

We use $\alpha=1/2,\gamma=4,\eta=0$. Starting from the
synthetic incidence matrix, we perform 10,000 attempted
Curveball trades followed by 2,500 attempted trades
before each of 199 retained matrices. Both degree
sequences are verified after each retained sample.
We estimate the mean and standard deviation in
Eq.~\eqref{eq:overlapz} using the sample mean and sample
standard deviation of the corresponding overlaps.
Since mixing has not been independently assessed, these
estimates are used exclusively for descriptive purposes.
The fixed-topology ensemble consists of 499 independent
within-discipline rank permutations. All random draws
use a fixed seed.

\begin{figure}[!htbp]
\centering\includegraphics[width=\linewidth]{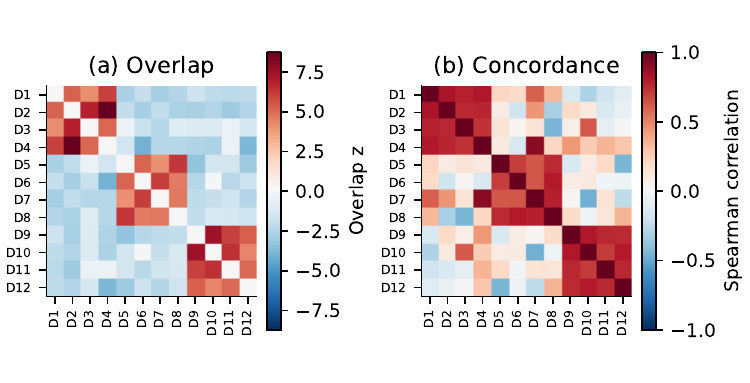}
\caption{Synthetic demonstration. (a) Standardized participation overlap $T_{jk}$
(Eq.~\eqref{eq:overlapz}) estimated from 199
degree-preserving randomizations. (b) Spearman rank concordance among common participants. Disciplines are displayed in their planted group order; this is a demonstration of the two statistics, not an inferred community-recovery benchmark.}
\par\smallskip\noindent\footnotesize Alt text: Two 12 by 12 heatmaps display three blocks of elevated participation overlap and rank concordance.\label{fig:syntheticnet}
\end{figure}

The generated network has 1,549 edges and discipline populations between 109 and 147. Mean standardized participation overlap is 5.57 within the planted groups and $-2.14$ between groups. The corresponding mean Spearman correlations are 0.746 and 0.066 (Fig.~\ref{fig:syntheticnet}). The overall mean of the pairwise correlations is 0.251, compared with approximately zero under independent rank permutations. The integrated excess of shared excellence per common participant (Eq.~\eqref{eq:link}) averages 0.072 within planted groups and 0.006 between them. These descriptive outcomes distinguish the two planted patterns, without presupposing that they are equivalent.

\begin{figure}[!htbp]
\centering\includegraphics[width=.95\linewidth]{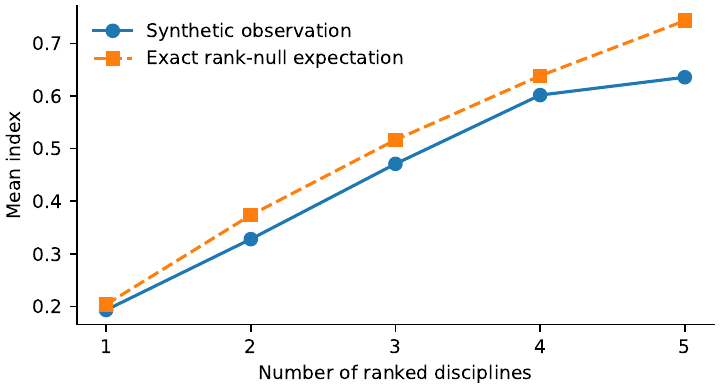}
\caption{Synthetic mean excellence by observed degree compared with the exact conditional rank-null mean from Eq.~\eqref{eq:exactmean}. The curves quantify the expected effect of participation breadth separately from the observed rank association.}
\par\smallskip\noindent\footnotesize Alt text: Both curves increase with degree; synthetic observations lie below the exact null curve.\label{fig:syntheticscores}
\end{figure}

The mean raw index is 0.403, below the exact rank-null expectation of 0.444. The root mean squared difference between the exact individual null means and their Monte Carlo estimates is 0.015. As illustrated in Fig.~\ref{fig:syntheticscores}, the mean index rises with degree in both the generated network and the null. The observed mean lies below the null expectation in every degree stratum for this realization. This is compatible with the mechanism discussed after Eq.~\eqref{eq:two}: concentrating strong performances among the same individuals reduces the number of people receiving strong leading scores. This comparison is descriptive. No significance test of the
population-level deviation is reported here, and such a test
would require the joint null distribution of the corresponding
aggregate statistic. The result is not proof of a universal
sign for the multilayer, heterogeneous case.


\section{Comparative empirical analysis}
We examine three competitive systems that allow us to
address complementary aspects of multidimensional excellence.
Alpine skiing provides a natural distinction between speed
and technical events. Cycling allows us to examine how
the choice of disciplines affects the interpretation of
participation overlap. Swimming, in turn, allows us to
distinguish two dimensions of specialization, stroke and
distance.

\subsection{Data construction and audit}
We analysed each sport separately by sex and calendar year.
For alpine skiing, we used the FIS points lists valid on
30 April in 2024--2026 for downhill, super-G, giant slalom
and slalom. For cycling, we used elite World Championship
placings in the road race, individual time trial, cyclo-cross,
Olympic cross-country mountain biking and individual pursuit
on the track (2010--2020). For swimming, we ranked valid
World Championship heat times across all heats in freestyle,
backstroke, breaststroke and butterfly at 50, 100 and 200~m
(2023--2025). We assigned midranks to ties.

In each case, $N_j$ counts athletes with a recorded placing
in the list or round analysed. The cycling window follows
the years covered by the published archive. For skiing and
swimming we used three consecutive annual lists or editions
with the same primary events. The comparison concerns
participation patterns within each system. Calendar years
need not coincide with sporting seasons, and the observation
periods do not support comparisons of concurrent trends.

We evaluated the fixed-margin counts $\Omega$ for alpine
skiing and cycling. In swimming we obtained exact structural
expectations under a separate block permutation model.
Sections S1--S3 of the Supplementary Information describe
eligibility, record linkage and coverage. Sections S1.4
and S2.4 check the counting algorithms by exhaustive
enumeration and comparison with Curveball simulations.

\subsection{Research questions and parameter selection}

We addressed four questions concerning the relationship
between participation and multidimensional excellence.

\begin{enumerate}

\item How does the distribution of participation across
disciplines differ between competitive systems?

\item How does the observed mean score compare with its
expectation under independent rank permutations given
the observed participation network?

\item How sensitive is the expected overlap between two
disciplines to the inclusion of other disciplines in
the network?

\item Do individuals who participate in several disciplines
also tend to perform well in them, and how does this
association affect aggregate excellence?

\end{enumerate}

The parameters are not treated as free coefficients to be optimized
in order to obtain a particular ordering of individuals. Instead,
they encode three distinct and explicitly stated choices:
the marginal valuation of additional achievements ($\alpha$),
the selectivity of individual achievements ($\gamma_*$), and
the relative importance of absolute versus relative rank
($\eta$).

These choices can be calibrated through interpretable reference
conditions. For example, $\alpha$ specifies the ratio between
successive coefficients in the ordered aggregation. Moreover,
at the reference ranking size $N_*$, requiring a relative score
$x_*\in(0,1)$ to receive a transformed score $w_*\in(0,1)$
determines
\begin{equation}
\gamma_*=\frac{\log w_*}{\log x_*}.
\label{eq:calibration}
\end{equation}
Finally, $\eta=0$ and $\eta=1$ represent the relative-rank
and asymptotically absolute-rank conventions, respectively.

For the empirical comparison, we used $\alpha=1/2$,
$\gamma_*=1$, $\eta=0$ and $N_*=1000$ in all three
systems. Under this specification, each successive
achievement receives half the weight of the preceding
one, and local scores retain the relative rank
normalization of Eq.~\eqref{eq:percentile}. The reference
size $N_*$ has no effect when $\eta=0$.

Using the same specification across systems allows us
to examine the effect of differences in participation
under a common valuation of achievements. Other parameter
choices may lead to different individual rankings.

\subsection{Comparative results}
\label{sec:empiricalresults}

\begin{figure}[!htbp]
\centering
\includegraphics[width=\linewidth]{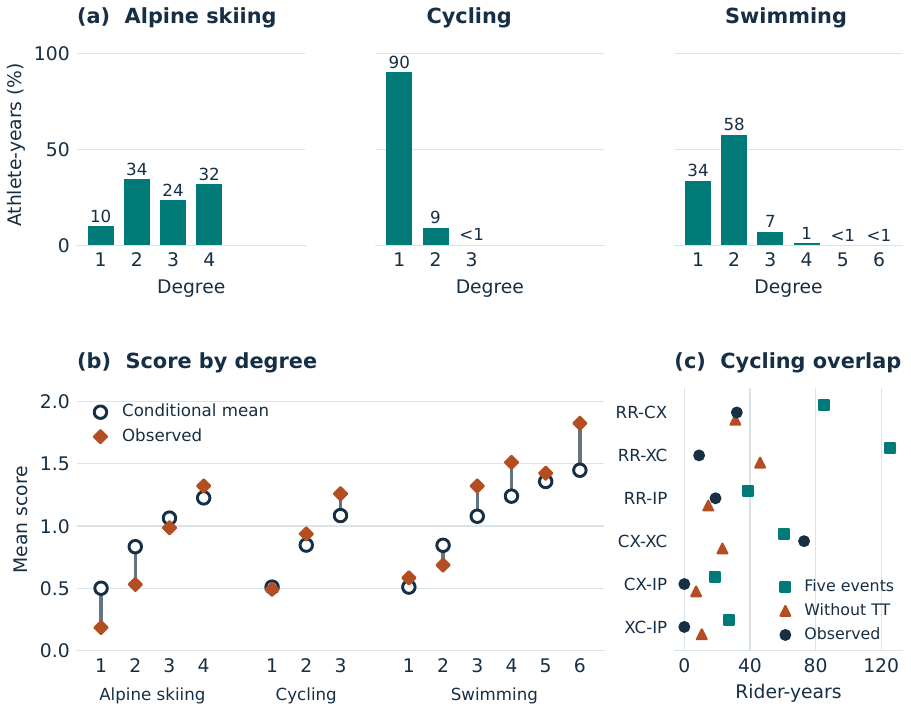}
\caption{Participation and conditional expectations.
(a) Degree frequencies within each sport, rounded to
whole percentages.
(b) Observed scores and expectations under independent
rank permutations within events, averaged over
athlete--years of each degree.
In swimming, $n_5=3$ and $n_6=1$.
(c) Observed overlaps and exact microcanonical
expectations summed over the 22 cycling strata.
The two event sets share six pairs. We recomputed
both degree sequences after removing the individual
time trial (TT). RR denotes road race, CX cyclo-cross,
XC cross-country mountain biking and IP individual
pursuit.}
\par\smallskip\noindent\footnotesize
Alt text: Three panels compare participation degree
distributions, observed and expected mean scores by
degree, and cycling event overlaps with and without
the individual time trial.
\label{fig:comparative}
\end{figure}

The three systems differ considerably in their patterns of
participation (Table~\ref{tab:comparison} and
Fig.~\ref{fig:comparative}). The proportion
of individuals ranked in a single discipline ranges from
10.0\% in alpine skiing to 90.3\% in cycling, with swimming
occupying an intermediate position. Despite these differences,
the observed mean score falls below its conditional
rank-permutation expectation in 33 of the 34 sex--year
strata. The only exception is men's cycling in 2016,
where the observed and expected means are nearly identical
(0.5196 and 0.5192, respectively). This pattern is consistent
with the concentration of high achievements discussed
in Section~\ref{sec:filtration}. Since athletes may
appear in several years, we report this comparison
descriptively.

\begin{table}[!htbp]
\centering
\small
\setlength{\tabcolsep}{5pt}
\caption{Participation and multidimensional excellence at
the reference parameters. Here $m$ is the number of
disciplines, $n$ the total number of athlete--year
observations, $M$ the number of ranked achievements and
$f_1$ the percentage of observations of degree one.
$\overline{S}$ and $\overline{\mu}$ denote the observed
and expected mean scores, respectively, weighting each
athlete--year observation equally.}
\label{tab:comparison}
\begin{tabular}{@{}lrrrrrr@{}}
\toprule
System & $m$ & $n$ & $M$ & $f_1$ (\%) &
$\overline{S}$ & $\overline{\mu}$\\
\midrule
Alpine skiing & 4  & 33,194 & 92,136 & 10.0 & 0.856 & 0.980\\
Cycling       & 5  &  5,602 &  6,171 & 90.3 & 0.536 & 0.543\\
Swimming      & 12 &  2,534 &  4,460 & 33.8 & 0.707 & 0.753\\
\bottomrule
\end{tabular}
\end{table}

In alpine skiing, the excess of joint achievement was
greater within the speed and technical groups than
between them in all six strata. None of the 1,999 permutations in each stratum
produced a contrast as large as the observed one.
After applying Holm's correction \citep{holm1979}
to the six one-sided tests, all adjusted $p$-values
were 0.003, the minimum attainable value in this
analysis (Supplementary Information, Section S1.3). In all six strata, participation overlap exceeded its
fixed-margin expectation for both within-group pairs
and for the cross-group pair of super-G and giant slalom
(Supplementary Information, Section S1.4).

Cycling illustrates the sensitivity of the
structural null model to the choice of disciplines.
The road race and cyclo-cross shared 32 rider--year
observations. The exact microcanonical expectation was
84.9 when the individual road time trial was included
and 31.1 when it was excluded, although the observed
overlap remained unchanged (Section S2).

In swimming, 84.3\% of event pairs contested by the same
swimmer across different distances shared the same stroke,
compared with an expected 26.7\% under a null model
preserving individual participation at each distance.
Among swimmers ranked in exactly two events, the mean
score was 0.0449 below its expectation under a more
restrictive null model in which ranks were permuted
only among swimmers with identical participation
profiles. This additional conditioning preserves the
distribution of performances within each profile.
By Eq.~\eqref{eq:two}, the observed deficit can therefore
be attributed entirely to the alignment of performances
within these profiles (Section S3).

Across a grid of 700 parameter settings spanning
$\alpha\in[0,0.95]$, $\gamma_*\in[0.25,16]$ and
$\eta\in[0,1]$, the lowest median Kendall
$\tau_b$ relative to the reference ranking was 0.768 in
alpine skiing, 0.782 in cycling and 0.540 in swimming.
The dominance criterion guaranteed that the relative
ordering could not be reversed by any admissible choice
of parameters for 75.0\%, 85.9\% and 62.6\% of
within-stratum pairs, respectively. Restricting the comparison to pairs in which both
individuals were ranked in at least two disciplines
gave corresponding percentages of 71.8\%, 64.8\%
and 80.3\%. (Supplementary
Information, Section S4, Fig.~S2 and Tables~S10--S11).

Swimming showed the greatest sensitivity to parameter
choices. Varying $\eta$ alone from zero to one reduced
the median Kendall $\tau_b$ to 0.543. This sensitivity
depended strongly on the reference ranking size and was
particularly pronounced in comparisons between specialists
and individuals ranked in several events (Supplementary
Information, Section S4.5).

\section{Discussion}
The approach separates ordinal excellence from the network of opportunities in which it is observed. Its central advantage is not a claim that one universal ordering of athletes exists, but an explicit characterization of the choices needed to construct such an ordering. Geometric discounting yields a bounded score with diminishing marginal credit, while the rank transformation controls how competitive positions are valued. The filtration identity shows that this score aggregates a full spectrum of excellence thresholds. Its precise conditional expectation under rank permutations makes it possible to distinguish high realized scores from high scores expected merely from multiple observed opportunities.

A noteworthy point is that association across local scores can affect the aggregate in unintuitive ways. Because the maximum and other leading order statistics drive the index, positive association among a person's rankings need not increase the population mean at fixed marginals: concentrating achievements in the same individuals can reduce the breadth of high scores across the population. The sign of an individual or system-level deviation from the null is therefore an empirical question. The proposed performance projection provides complementary information rather than a redundant visualization of the index.

\subsection{Size, selectivity and hard thresholds}
Our relative normalization assigns identical scores to first-ranked performers, irrespective of competitive population size. Ranking population size is not a direct measure of competitive difficulty. Larger fields may reflect a popular discipline, a broader eligibility rule or a more complete reporting system. Rewarding size directly would embody a distinct assumption, which could be implemented through a bounded factor $v(N_j)\in(0,1]$, e.g.
\begin{equation}
v(N)=1-\exp(-N/N_0),\qquad \widetilde w_{ij}=v(N_j)w_{ij}.
\end{equation}
This changes the equal-champion convention and introduces a reference scale $N_0$; it is not part of our baseline definition. As an alternative, a hard cutoff in absolute rank defines
\begin{equation}
w^{(K)}_{ij}=w_{ij}\mathbf{1}\{r_{ij}\leq K\}.
\end{equation}
The resulting $S$-$K$ family (e.g. $K=10,100,1000$) provides interpretable cases focusing on top-$K$ achievements, but creates discontinuities and discards all ranks below the threshold. Another convention is to truncate and renormalize the top $\min(K,N_j)$ ranking; this is a different indicator and should not be conflated with a cutoff applied to the original normalized scores.

\subsection{Taxonomy and nonindependence of disciplines}
Splitting one discipline into several near-equivalent ranking lists can increase the index even if no new capability is demonstrated. This is a genuine limitation of any breadth-rewarding, discipline-symmetric aggregation. An exact duplicate of a list, for example, gives an individual additional positive credit whenever $\alpha>0$. The geometric bound limits but does not eliminate this effect. A related issue arises in multilayer representations
of urban transport, where individual lines can be
treated as separate layers or grouped according to
the mode of transport \citep{aleta2017}.

The choice of disciplines also affects the structural
null model. In cycling, 401 of the 411 rider--year
observations shared by the road race and the individual
time trial had no recorded cyclo-cross classification
in the same year. Including the time trial therefore
increases the degrees of many road cyclists without
increasing their observed overlap with cyclo-cross.
The microcanonical ensemble redistributes the additional
pair incidences subject to the degree constraints,
without accounting for the close relationship between
the two road events. This helps explain why the expected
overlap between road racing and cyclo-cross increases
from 31.1 to 84.9.

The sensitivity of the structural baseline to the
choice of disciplines is therefore a limitation when
interpreting departures from the null model. A hierarchical
null model could additionally preserve individual degrees
within predefined families of disciplines, allowing
comparisons conditional on this structure. The distance-conditioned null model used in swimming
provides an example of this approach (Section S3).

At the individual level, a hierarchical extension of the index could aggregate achievements within predefined families first and then between families, or introduce a network-informed redundancy penalty using similarities estimated in a disjoint observation period. Such extensions change the interpretation of the basic index and are not introduced here as free modifications.

Sporting participation is influenced by institutional eligibility, opportunity, resources, calendars, age, injury and strategic decisions. The conditional rank-null model controls for observed ranked participation, not these unobserved mechanisms. A positive concordance between disciplines can stem from shared skills, selection into both disciplines or other common causes. Longitudinal analyses and independent physiological or institutional data would be needed to address causal transfer. Similarly, a cross-sport comparison of rankings measures realized ordinal achievement under an agreed convention, not a universal physiological measure of athletic ability.

\subsection{Beyond competitive sport}
The framework may be useful for other bipartite systems with multiple ordinal rankings, such as researchers and fields, institutions and activity domains or countries and product categories. The methodological prerequisites are nonredundant domains, meaningful rank populations and traceable entity identities. Economic complexity measures and ecological specialization metrics provide important comparison points; the present approach differs in attaching explicit ordinal achievements to participation edges and using a common threshold filtration. Cross-domain claims require direct validation rather than extrapolation from sporting data.

\section{Conclusions}

We have formulated a bounded, geometrically discounted
index of multidimensional excellence on weighted
bipartite networks and derived its filtration
representation and exact conditional null moments.
The index makes the trade-off between specialization
and versatility transparent and allows different
sensitivities to relative and absolute rank.

The comparison of alpine skiing, cycling and swimming
illustrates how differences in participation and in
the choice of disciplines affect the interpretation
of multidimensional excellence. Despite these
differences, the observed mean score fell below its
conditional expectation in 33 of the 34 sex--year
strata. Moreover, a substantial fraction of pairwise
comparisons satisfied the sufficient condition for
parameter-independent dominance.

Whether similar patterns arise in other bipartite
systems, such as international trade or scientific
production, remains an open question.

\section*{Data and code availability}

The analysis scripts, synthetic data and numerical
results are publicly available at
\url{https://github.com/carlosgracialazaro/multidimensional-excellence}.
The original empirical data sources and the procedures
used to construct the networks are described in the
Supplementary Information. Redistribution of third-party
data is subject to the terms of the respective
providers.


\section*{Acknowledgements}

The author conceived the study, formulated the research question and the excellence index, established the theoretical framework, explored the mathematical derivations, identified the empirical datasets, and wrote the manuscript. ChatGPT (OpenAI) was used during the development of this work to assist with dataset processing, figure preparation, and linguistic revision. All scientific and methodological decisions were made by the author, who verified the outputs and assumes full responsibility for the content, interpretation, and conclusions of the work.

\section*{Declaration of competing interest}
The author declares that he has no known competing financial interests or personal relationships that could have appeared to influence the work reported in this paper.

\bibliographystyle{unsrtnat}
\bibliography{references}
\end{document}


\begin{center}
{\Large\bfseries Supplementary Information\par}
\medskip
{\large The network structure of multidimensional excellence:
Rank aggregation, specialization and versatility\par}
\end{center}
\tableofcontents
\clearpage
\section{Alpine skiing (FIS)}
\label{sec:FIS}

\subsection{Sampling and network construction}
\label{sec:FIS_sampling}

\textbf{Sampling rule.} We selected the published list valid on 30 April in each of 2024, 2025 and 2026 from the \href{https://www.fis-ski.com/DB/alpine-skiing/fis-points-lists.html?mi=menu-fis-points}{FIS Alpine Skiing points archive}. The three official CSV exports (Table~\ref{tab:FIS_sources}) contain both sex categories. We retained the full open ranking within each category without an additional age filter. Each file contained one row per FIS code. File hashes are recorded in \texttt{sources.csv}.

\begin{table}[!htbp]
\centering\small
\caption{Source files and coverage. Registry totals include athletes without a position in the four primary events.}
\label{tab:FIS_sources}
\medskip

\begin{tabular}{lrrrrr}\toprule
Season & List & ID & Calculated & Valid in April & Rows\\\midrule
2023/24 &21&390&9 Apr 2024&11--30&12,844\\
2024/25 &21&412&15 Apr 2025&17--30&12,930\\
2025/26 &22&452&21 Apr 2026&23--30&13,144\\\bottomrule
\end{tabular}
\end{table}

An edge requires a published position. In all 30 sex--year--event combinations the positions matched ascending competition ranks of the points, including ties. We used midranks for scoring. Zero points are valid. A score of 999.99 with an official position was retained in the primary analysis. We also removed these entries and recomputed ranks and population sizes as a sensitivity check.

\begin{table}[!htbp]
\centering\small
\caption{Distinct ranked athletes $n$, event sizes and counts $n_k$ of athletes ranked in exactly $k$ events. DH denotes downhill, SG super-G, GS giant slalom and SL slalom. M and W follow the source categories.}
\label{tab:FIS_counts}
\medskip
\setlength{\tabcolsep}{4pt}
\begin{tabular}{llrrrrrrrrr}\toprule
Year&Sex&$n$&DH&SG&GS&SL&$n_1$&$n_2$&$n_3$&$n_4$\\\midrule
2024 & M & 6622 & 2304 & 3848 & 6209 & 6219 & 700 & 2085 & 1638 & 2199\\
2024 & W & 4377 & 1340 & 2372 & 4119 & 4160 & 419 & 1582 & 1096 & 1280\\
2025 & M & 6608 & 2307 & 3778 & 6237 & 6193 & 674 & 2179 & 1537 & 2218\\
2025 & W & 4414 & 1330 & 2319 & 4163 & 4198 & 419 & 1668 & 1053 & 1274\\
2026 & M & 6715 & 2422 & 3835 & 6348 & 6275 & 685 & 2223 & 1479 & 2328\\
2026 & W & 4458 & 1362 & 2338 & 4192 & 4268 & 417 & 1703 & 1015 & 1323\\
\bottomrule\end{tabular}
\end{table}

Table~\ref{tab:FIS_counts} shows that only 9.35--10.57\% of athletes had degree one. Between 28.86 and 34.67\% appeared in all four rankings. The FIS rules allow earlier points to persist. The degree therefore describes breadth of ranking coverage, which can exceed the number of events actually contested during a season.

\textbf{Combined event.} Adding alpine combined (AC) left all six athlete populations unchanged. AC fell from 2,697 ranked athletes in 2024 to 2,149 in 2025 and 1,772 in 2026. All 1,772 AC entries in 2026 carried the base-list marker (*). We retain AC as a sensitivity analysis. The 2025/26 \href{https://assets.fis-ski.com/f/252177/x/11de81d850/fis_points_rules_27-09-25.pdf}{FIS Points Rules}, sections 4.2 and 5.2, describe carry-over and flags. Flag frequencies are recorded by year to avoid assuming stable coding.
\clearpage
\subsection{Individual scores and conditional dispersion}
\label{sec:FIS_scores}
The primary analysis uses $\alpha=1/2$, $\gamma_*=1$, $\eta=0$ and $N_*=1000$. The reference size cancels at $\eta=0$. Within each stratum the local score is $w_{ij}=1-(r_{ij}-1)/N_j$ for ranked achievements. The index sums scores in decreasing order with weights $1,1/2,1/4,1/8$.

\textbf{Conditional calculation.} Within each discipline we assign the observed scores uniformly without replacement to its ranked athletes, independently across disciplines. Individuals sharing a neighbourhood have identical marginal null moments. We evaluated each distinct profile once. For the survival function $p_j(t)$ of the scores in event $j$, let $P_i(t)=\prod_{j\in D_i}(1-p_j(t)/2)$. For $s\leq t$ define
\begin{equation} 
\label{eq:FIS_Q}
Q_i(s,t)=\prod_{j\in D_i}(1-p_j(s)/2-p_j(t)/4).
\end{equation}
Extend $Q_i$ symmetrically. Then
\begin{equation} 
\label{eq:FIS_moments}
\mu_i=2\left(1-\int_0^1 P_i(t)\,dt\right),\qquad
\sigma_i^2=4\left[\int_{[0,1]^2} Q_i(s,t)\,ds\,dt-
\left(\int_0^1P_i(t)\,dt\right)^2\right].
\end{equation}
The implementation uses the union of score breakpoints. On the upper triangle each term of the expanded product separates as $f(s)g(t)$. For interval widths $h_k$, its contribution across both triangles is
\begin{equation} 
\label{eq:FIS_prefix}
\sum_k h_k g_k\left(2\sum_{\ell<k} h_\ell f_\ell+h_k f_k\right).
\end{equation}
The diagonal squares enter once. Prefix sums avoid a dense matrix over all score levels. The expansion has $2^{d_i}$ terms and is practical for this pilot.

\begin{table}[!htbp]
\centering\small
\caption{Mean observed and expected scores, range of conditional standard deviations, mean standardized score and Pearson correlation with degree.}
\label{tab:FIS_scores}
\medskip

\begin{tabular}{llrrrrrr}\toprule
Year&Sex&$\bar S$&$\bar\mu$&$\min\sigma$&$\max\sigma$&$\bar Z$&$r(d,Z)$\\\midrule
2024 & M & 0.8575 & 0.9850 & 0.2784 & 0.3118 & -0.4069 & 0.4647\\
2024 & W & 0.8518 & 0.9736 & 0.2784 & 0.3118 & -0.3890 & 0.4314\\
2025 & M & 0.8594 & 0.9843 & 0.2784 & 0.3118 & -0.3993 & 0.4396\\
2025 & W & 0.8490 & 0.9697 & 0.2784 & 0.3118 & -0.3859 & 0.4258\\
2026 & M & 0.8617 & 0.9858 & 0.2784 & 0.3118 & -0.3967 & 0.4404\\
2026 & W & 0.8516 & 0.9708 & 0.2784 & 0.3118 & -0.3814 & 0.4000\\
\bottomrule\end{tabular}
\end{table}

As shown in Table~\ref{tab:FIS_scores}, no profile had near-zero conditional dispersion at the reference parameters. The residual correlation between degree and standardized score motivates a second null model that preserves event-specific score distributions within participation profiles (Section~\ref{sec:FIS_speed}). Standardization centres each profile in expectation under the chosen null. It imposes no zero-correlation constraint on observed data. The six overlapping populations are analysed separately. We make no independence assumption across years or athletes.
\clearpage
\subsection{Speed and technical events}
\label{sec:FIS_speed}
We specified two pairs before inspecting the rankings, DH--SG and GS--SL. The other four pairs link speed and technical events. For each pair, let $M_{jk}$ be the mean of $\min(w_{ij},w_{ik})$ over athletes ranked in both. Define $e_{jk}=M_{jk}-\int_0^1p_j(t)p_k(t)\,dt$, the integrated excess per shared athlete. Each pair receives equal weight within its class.
\begin{equation} 
\label{eq:FIS_delta}
\Delta=\tfrac12(e_{\mathrm{DH,SG}}+e_{\mathrm{GS,SL}})
-\tfrac14\sum_{j\in\{\mathrm{DH,SG}\}}\sum_{k\in\{\mathrm{GS,SL}\}} e_{jk}.
\end{equation}
\begin{table}[!htbp]
\centering\small
\caption{Observed contrast, permutation standard deviation, sensitivity excluding 999.99 points, and exploratory profile-conditioned results. The last two columns give the profile-null mean of the uncentred contrast in $M$ and the observed uncentred contrast minus that mean.}
\label{tab:FIS_contrasts}
\medskip

\begin{tabular}{llrrrrr}\toprule
Year&Sex&$\Delta$&Null SD&Exclusion&Profile mean&Residual\\\midrule
2024 & M & 0.0370 & 0.0023 & 0.0362 & -0.0219 & 0.0589\\
2024 & W & 0.0383 & 0.0030 & 0.0380 & -0.0208 & 0.0591\\
2025 & M & 0.0393 & 0.0023 & 0.0384 & -0.0216 & 0.0609\\
2025 & W & 0.0386 & 0.0031 & 0.0380 & -0.0216 & 0.0602\\
2026 & M & 0.0406 & 0.0023 & 0.0399 & -0.0233 & 0.0639\\
2026 & W & 0.0393 & 0.0030 & 0.0382 & -0.0216 & 0.0608\\
\bottomrule\end{tabular}
\end{table}

\textbf{Joint permutation test.} For the contrast in Table~\ref{tab:FIS_contrasts}, each replicate permuted every column among its ranked athletes and recomputed the six pair statistics jointly. None of 1,999 draws per stratum reached the observed contrast. The one-sided Monte Carlo estimate $(1+b)/(1+B)$ was 0.0005 in each stratum, the simulation resolution. Holm adjustment across six tests gives 0.003. These tests concern a specified partition conditional on participation. They do not test community recovery or the binary topology.

\textbf{Exploratory follow-up.} After observing the degree association, we additionally permuted each column within exact four-event participation profiles, preserving the performance distribution of each profile in each event. This yielded negative mean contrasts under the restricted null. Observed contrasts exceeded every one of 999 draws per stratum. The conditional excess remained positive. These checks use the same observations and require independent replication.

\textbf{Pairwise pattern.} Within shared participants, Spearman correlations ranged from 0.793 to 0.844 for DH--SG and 0.828 to 0.842 for GS--SL. SG--GS provided the strongest cross-group association (0.474--0.517), while DH--SL was close to zero ($-0.047$ to $-0.0002$). The six pair estimates per stratum are in \texttt{pairs.csv}.

\textbf{Longitudinal feasibility.} Among athletes ranked in 2025, 584 athlete--event pairs newly appeared in 2026 after absence from that event in both earlier snapshots. Absence from the entire 2024 list also counts as absence. This exploratory count includes multiple events per athlete and may include re-entry. Predictive validation is pending.

\clearpage
\subsection{Participation overlap at fixed degrees}
\label{sec:skitop}

We asked whether the two pairs with strong performance concordance
in Section S1.3 also shared more skiers than expected from the event
sizes and individual degrees. This exploratory comparison uses the
uniform distribution over labelled binary matrices with both margins
fixed. It uses only the presence of a published position.

\textbf{Exact calculation.} All $f$ rows of degree four are forced.
Removing them subtracts $f$ from every column and every pair overlap
without changing the number of admissible matrices. Only 39--105
downhill places then remain in each stratum. We filled downhill first
using the column recursion of Section S2.2. Among the three remaining
columns, rows of residual degree three are again forced. If $a$ and $b$
rows now require one and two entries, respectively, and the remaining
column sums are $t,u,v$, the completion count is
\[
 \sum_{l=0}^{b}\binom{b}{l}\binom{a}{t-l}
              \binom{a-t+2l}{u-b+l}.
\]
Infeasible terms vanish. Choosing $l$ degree-two rows for the first
column leaves $b-l$ rows requiring both remaining columns. Of the
$a-t+2l$ rows requiring one entry, exactly $u-b+l$ must take the second.

For a pair $j,k$, let $X=O_{jk}-f$ and let $A$ count completions
summed over one labelled residual row whose neighbourhood includes
both events. Let $B_2$ be the corresponding sum over ordered pairs
of distinct such rows. For each choice we sum over all admissible
neighbourhoods of the marked rows and count the remaining matrices
with the reduced margins. Each matrix contributes $X$ and $X(X-1)$
times, respectively. Thus
\[
 \mathbb E_{\rm top} O_{jk}=f+A/\Omega,\qquad
 \operatorname{Var}_{\rm top} O_{jk}
 =(B_2+A)/\Omega-(A/\Omega)^2 .
\]

\textbf{Standardized overlap.} Entries are $T_{jk}$ from the main text,
computed from exact moments and rounded for display.
\begin{center}\small
\begin{tabular}{@{}llrrrrrr@{}}
\toprule
Year & Sex & DH--SG & GS--SL & DH--GS & DH--SL & SG--GS & SG--SL\\
\midrule
2024 & M & 16.61 & 5.25 & $-2.67$ & $-16.40$ & 4.47 & $-5.65$\\
2024 & W & 16.45 & 4.78 & $-2.92$ & $-13.30$ & 1.82 & $-3.65$\\
2025 & M & 27.11 & 5.87 & $-4.55$ & $-24.09$ & 5.27 & $-6.29$\\
2025 & W & 21.71 & 3.82 & $-3.60$ & $-20.35$ & 4.78 & $-4.68$\\
2026 & M & 23.95 & 6.47 & $-4.52$ & $-22.64$ & 4.04 & $-4.52$\\
2026 & W & 17.64 & 4.06 & $-1.54$ & $-16.89$ & 4.33 & $-5.42$\\
\bottomrule
\end{tabular}
\end{center}

DH--SG and GS--SL exceeded expectation in all six strata, as did
SG--GS across the two groups. For DH--SG the excess was only
1.15--2.26\% of the expected overlap. The small null standard
deviations (0.86--2.07 skiers) explain the large standardized values.
We report these residuals descriptively.

\textbf{Checks.} Direct enumeration of all 65,536 binary $4\times4$
matrices confirmed all three integer counts for each of 16,145
distinct labelled margin combinations and six pairs. For each ski
stratum we also ran 16 separately seeded Curveball chains from the
observed residual matrix with $r$ rows, discarding $100r$ trades
and making $5r$ further attempts before each of 1,000 retained draws.
Across 36 comparisons, absolute errors in the simulated means were
below 0.061 skiers and relative errors in standard deviations below
1.3\%. Lag-one autocorrelation reached 0.447. The simulations serve
only as a check on the exact calculations.

\clearpage
\section{Cycling at the UCI World Championships}
\label{sec:cycling}
\subsection{Event selection and record linkage}

The unit is a rider in one calendar year. Cyclo-cross and road
championships held in the same year need not belong to aligned
seasons. These networks describe recorded championship placings.

\textbf{Source.} We used J.~Korf (2023), \emph{UCI race results 2010--2020},
Mendeley Data, version 2, \href{https://doi.org/10.17632/mkzht8948x.2}{doi:10.17632/mkzht8948x.2}
(\href{https://creativecommons.org/licenses/by/4.0/}{CC BY 4.0}).
We used the advertised period, excluding additional 2021 records.
We selected World Championship lists coded Elite, excluding separate
junior, under-23 and masters lists. We applied no further age filter.
Event selection followed inspection of coverage. Comparisons are exploratory.

\textbf{Eligibility.} $N_j$ counts riders with recorded positive numerical
places in each sex, year and event. Unplaced riders, including unclassified
non-finishers, contribute no edge. We retained 236 ranked records marked
\texttt{LAP}. Counts therefore refer to classified riders, irrespective of
laps completed. The archive cannot establish the number of starters.

The four-event network includes the road race (RR), cyclo-cross (CX), Olympic cross-country mountain biking (XC) and individual pursuit on the track (IP). Each represents one cycling discipline. We expanded the network by adding the individual road time trial (TT), then examined the alternative of retaining TT alone for road cycling. The two road events award separate titles. Their inclusion gives road riders two opportunities to appear.

\begin{table}[!ht]
\centering\small
\caption{Recorded placings across eleven editions and counts of rider-years by degree in the five-event network. Each year contributes a separate ranking per event and category.}
\label{tab:cycounts}
\begin{tabular}{@{}lrrrrrrrrr@{}}
\toprule
Category & RR & TT & CX & XC & IP & $n$ & $n_1$ & $n_2$ & $n_3$\\
\midrule
F &922&512&428&612&212&2316&1968&326&22\\
M &1055&660&593&942&235&3286&3089&195&2\\
\bottomrule
\end{tabular}
\end{table}

\textbf{Identity audit.} The archive provides no UCI rider ID. Decoding literal hexadecimal escapes in 19 names as Windows-1252 linked two previously separate 2010 results. Within each sex and year, full name, country and archived age gave the same partition as decoded names alone, with or without case, punctuation, spacing and accent normalization. Archived age is unrelated to our eligibility rule. No key occurred twice in one event. Homonyms and spelling changes remain possible. We assigned new identifiers in each stratum, so the 5,602 rider-years in Table~\ref{tab:cycounts} can include repeated riders.

\textbf{Rank audit.} All 110 lists contained distinct positive integer positions starting at one. Ten lists in seven strata had internal gaps totalling 12 positions. We ranked the available rows consecutively within each list, with $N_j$ equal to its recorded size. A gap need not indicate a missing rider. Consecutive ranks do not establish completeness either. The sensitivity analysis excludes all seven affected strata. Annual sizes and degree counts are in \texttt{summary.csv}.

\clearpage
\subsection{How event choice changes the structural baseline}

In the expanded network, 545 of 5,602 rider-years (9.73\%) had at least two placings. Removing TT left 131 of 4,867 (2.69\%). Removing RR instead left 122 of 4,072 (3.00\%). These denominators change because riders with no remaining placing leave the network. The five-event projection contains $521+3\times24=593$ pair incidences, of which 411 (69.3\%) join the two road events. After excluding all strata with rank gaps the corresponding share was 264 of 392 (67.3\%).

\begin{table}[!ht]
\centering\small
\caption{Observed overlaps and exact expected counts under uniform binary networks with fixed degrees. Expectations are summed across 22 strata after refitting the margins for each event set. A dash denotes an excluded event.}
\label{tab:cystruct}
\begin{tabular}{@{}lrrrrrr@{}}
\toprule
&\multicolumn{3}{c}{Observed}&\multicolumn{3}{c}{Expected}\\
\cmidrule(lr){2-4}\cmidrule(l){5-7}
Pair & F & M & Total & All five & Without TT & Without RR\\
\midrule
RR--TT &261&150&411&98.6&--&--\\
RR--CX &26&6&32&84.9&31.1&--\\
RR--XC &9&0&9&125.4&46.2&--\\
RR--IP &18&1&19&38.8&14.6&--\\
TT--CX &9&1&10&47.1&--&23.3\\
TT--XC &1&1&2&70.2&--&35.1\\
TT--IP &25&12&37&21.7&--&10.7\\
CX--XC &43&30&73&60.5&23.2&30.2\\
CX--IP &0&0&0&18.5&7.2&9.1\\
XC--IP &0&0&0&27.2&10.6&13.6\\
\bottomrule
\end{tabular}
\end{table}

RR--CX illustrates the sensitivity of the comparison. Its 32 shared rider-years lie close to the four-event expectation and well below the five-event expectation (Table~\ref{tab:cystruct}). Adding TT reallocates the expected overlap across pairs because it changes the row degrees. In contrast, CX--XC exceeds its expectation under all three choices, while RR--XC falls below both applicable expectations.

\textbf{Exact fixed-margin baseline.} Let $C(N;b,c)$ count labelled binary matrices with column totals $N$, $b$ specified rows of degree two, $c$ of degree three and $\sum_j N_j-2b-3c$ of degree one. Infeasible counts are zero. With $e_j$ denoting a unit vector and $v=N-e_j-e_k$, conditioning on one shared row gives
\[
 \mathbb{E}_{\rm top} O_{jk}=
 \frac{b\,C(v;b-1,c)+c\sum_{\ell\ne j,k} C(v-e_\ell;b,c-1)}
 {C(N;b,c)} .
\]
A degree-two row uses exactly the two columns, whereas a degree-three row needs a third column. We evaluate counts recursively, grouping rows by remaining degree as in \href{https://doi.org/10.1214/13-AOS1131}{Miller and Harrison (2013)}. To fill a column of size $q$, select $x_d$ of the $a_d$ rows of residual degree $d$ with $\sum_d x_d=q$. Weight each continuation by $\prod_d\binom{a_d}{x_d}$ and reduce the selected degrees by one. Memoization and integer arithmetic give exact counts. Section S2.4 checks the recursion against direct enumeration and Curveball. An independent rejection sampler with 1,999 accepted draws per stratum and specification reproduced all 22 summed expectations to within 0.18 incidences.

\clearpage
\subsection{Separating shared participation from performance alignment}

At $\alpha=1/2$, $\gamma_*=1$, $\eta=0$ and $N_*=1000$, the five-event mean $S$ was 0.551 for F and 0.526 for M. The corresponding conditional means were 0.563 and 0.528. We enumerated the product of the incident rank lists for each distinct profile, feasible because $d_i\le3$. Conditional standard deviations ranged from 0.288 to 0.312. The means weight each rider-year equally within category.

For a pair with $O=|I|>0$ shared riders in one stratum, write $H=\sum_{i\in I}\min(w_{ij},w_{ik})$ and $H_0=O\int_0^1p_j(t)p_k(t)\,dt$. Under a random pairing of the two score lists restricted to the shared riders, the expected sum is
\[
 H_I=\frac{1}{O}\sum_{a\in I}\sum_{b\in I}\min(w_{aj},w_{bk}).
 \qquad L_{jk}=\underbrace{H_I-H_0}_{\text{shared margins}}
              +\underbrace{H-H_I}_{\text{alignment}} .
\]
The first term measures how the two score distributions among shared riders differ jointly from the full-list baseline. The second measures the contribution of the actual pairing given those distributions. It vanishes for a single shared rider. For $O=0$ all three sums are zero. Only 76 of the 220 pair-by-stratum cells contain two or more shared riders.

\begin{table}[!ht]
\centering\small
\caption{Joint performance in the five-event network. Entries sum stratum-specific quantities before rounding. Pairs with no common riders are omitted.}
\label{tab:cyalignment}
\begin{tabular}{@{}lrrrrr@{}}
\toprule
Pair & $O$ & $H$ & $H_0$ & $H_I-H_0$ & $H-H_I$\\
\midrule
RR--TT&411&186.602&140.215&32.471&13.916\\
RR--CX&32&18.303&10.969&5.988&1.346\\
RR--XC&9&5.438&3.073&2.484&$-0.119$\\
RR--IP&19&7.777&6.650&0.736&0.390\\
TT--CX&10&5.607&3.446&1.936&0.225\\
TT--XC&2&0.096&0.683&$-0.587$&0.000\\
TT--IP&37&21.654&12.979&6.846&1.829\\
CX--XC&73&34.410&25.038&6.600&2.772\\
\bottomrule
\end{tabular}
\end{table}

For RR--CX, the shared margins account for 5.99 of the 7.33 excess units (Table~\ref{tab:cyalignment}). The excess was 7.43 in F and $-0.09$ in M, with only six shared male rider-years. Excluding strata with gaps left 24 shared rider-years and an excess of 5.71, including 4.77 from shared margins. Most of the pooled excess is attributable to the score margins of shared riders. The small shared sets and repeated athletes limit inference. We report descriptive totals without treating years or pair incidences as independent replicates.

\clearpage
\subsection{Checks on the fixed-margin expectation}
\label{sec:cyclechecks}

\textbf{Scope of the calculation.}
We evaluated $\Omega$ for alpine skiing (Section S1.4) and cycling.
The five-event cycling networks contained 156--373 riders per sex
and year, with maximum degree three. We repeated the count after
removing either road event. The block permutations in Section S3
give an exact expectation without evaluating $\Omega$.

\textbf{Exhaustive enumeration.}
For each labelled row we listed every subset of columns of the
required size. We enumerated their Cartesian product, grouped the
matrices by their column sums and tallied each pair overlap directly.
We compared the number of matrices and the sum of each overlap
with the denominator and numerator, respectively, in Section S2.2.
The checks used integer equality before division.

\begin{center}\small
\begin{tabular}{@{}clrrr@{}}
\toprule
Columns & Row degrees & Matrices & Margin sets & Pair checks\\
\midrule
3 & $(1,1,2,2)$ & 81 & 19 & 57\\
4 & $(1,2,3,2)$ & 576 & 79 & 474\\
5 & $(1,1,2,3,3)$ & 25,000 & 581 & 5,810\\
\midrule
Total &&25,657&679&6,341\\
\bottomrule
\end{tabular}
\end{center}
All counts and overlap sums agreed. These small cases test the
implementation for the row degrees encountered in cycling.

\textbf{Independent Curveball implementation.}
For each of 22 strata and three event sets we started 32 separately
seeded chains at the observed matrix. Each trade draws two distinct
rows uniformly, keeps shared events fixed and repartitions the
remaining events uniformly subject to both row degrees. Unchanged
allocations are allowed. With $n$ nonempty rows we discarded
$100n$ attempted trades and made $5n$ more before each of 1,000
retained matrices per chain. We checked both margins in every draw.

For each pair we summed the overlaps over strata at matching chain
and draw indices. The Monte Carlo standard error (MCSE) is the
standard deviation of the 32 resulting chain means divided by
$\sqrt{32}$. Errors below are in rider--years. RMSE denotes the
root mean squared difference from the exact totals across pairs.

\begin{center}\small
\begin{tabular}{@{}lrrrr@{}}
\toprule
Event set & Pairs & RMSE & Max. absolute error & Max. MCSE\\
\midrule
All five &10&0.03250&0.07135&0.06019\\
Without TT &6&0.02187&0.03427&0.03402\\
Without RR &6&0.00717&0.01223&0.02745\\
\bottomrule
\end{tabular}
\end{center}

For RR--CX, the simulated and exact totals were 84.861 and 84.932
with TT, and 31.128 and 31.105 without TT. Across the 484
stratum-specific estimates the largest absolute error was 0.0321.
The largest absolute lag-one autocorrelation was 0.094 and the
largest classical unsplit $\widehat R$ was below 1.001.
These diagnostics concern the overlap means in these networks.
They do not establish mixing for tail probabilities or other
networks. Files \texttt{cells.csv} and \texttt{totals.csv} report
all comparisons.

\clearpage
\section{Stroke and distance in championship swimming}
\label{sec:swimming}
\subsection{Comparable rankings across strokes and distances}

Swimming allows two distinct comparisons. A swimmer may contest several distances in one stroke or swim the same distance in several strokes. To separate these patterns, we selected the four individual stroke categories offered at each of 50, 100 and 200~m. The resulting 12 events form a balanced design in freestyle, backstroke, breaststroke and butterfly. Freestyle denotes the event category. We use the three longer freestyle events (400, 800 and 1500~m) and the two individual medleys (200 and 400~m) in a sensitivity analysis.

\textbf{Sources and scope.} We used the official OMEGA results for the long-course World Aquatics Championships in
\href{https://www.omegatiming.com/2023/world-aquatics-championships-sw-live-results}{Fukuoka (2023)},
\href{https://www.omegatiming.com/2024/world-aquatics-championships-swm-live-results}{Doha (2024)} and
\href{https://www.omegatiming.com/2025/world-aquatics-championships-swm-live-results}{Singapore (2025)}.
Each ranking orders valid preliminary times across all heats of one individual event. This common round avoids selecting finalists or combining repeated swims. We excluded relays, swim-offs, later rounds, non-starts and disqualifications (165 and 47 across all 17 events, including 138 and 35 in the primary 12). The analysis describes heat performances among selected entrants. Qualification tactics may influence these times.

\textbf{Audit.} Within each edition we linked results by the LENEX athlete identifier. Identifiers were unique among athlete records. We analysed each sex and edition separately. For all 102 individual lists, competition ranks reconstructed from times agreed with published places. We also matched every ranked entry to the corresponding PDF results book by event number, heat and lane. Both formats share a provider. We used midranks for ties, which affected 428 of the 4,460 primary entries. Source URLs and SHA-256 digests are in \texttt{sources.csv}.

\begin{table}[!ht]
\centering\small
\caption{Coverage by edition and sex. The full programme contains 17 individual events. For the balanced design, $n$ counts swimmers, $M$ counts ranked swims and $n_q$ counts swimmers of degree $q$.}
\label{tab:swcoverage}
\begin{tabular}{@{}llrrrrrrr@{}}
\toprule
Year&Sex&$n_{17}$&$M_{17}$&$n$&$M$&$n_1$&$n_2$&$n_{\geq 3}$\\\midrule
2023&F&443&866&382&691&124&215&43\\
2023&M&560&1038&487&841&178&271&38\\
2024&F&391&761&350&634&105&211&34\\
2024&M&501&948&437&758&148&260&29\\
2025&F&431&843&383&695&119&224&40\\
2025&M&567&1010&495&841&183&283&29\\\midrule
Total&&2893&5466&2534&4460&857&1464&213\\\bottomrule
\end{tabular}
\end{table}

The primary rankings ranged from 25 to 119 swimmers. Of 2,534 swimmer-editions, 1,677 (66.2\%) included at least two events. The maximum degree was six. The totals count returning swimmers separately in each edition.

\clearpage
\subsection{Conditional overlap along each dimension}
\label{sec:swblocks}

Of 2,217 unordered pairs of events linked by a swimmer in one edition, 1,459 shared a stroke, 486 shared a distance and 272 shared neither. The opportunities for these matches differ. To assess stroke repetition, we condition on how many strokes each swimmer contested at each distance. To assess distance repetition, we condition on the number of distances contested in each stroke.

\textbf{Conditional randomization.} For the first comparison, a block $b$ is a distance. Write $X_{ib\ell}=1$ if swimmer $i$ has a placing in stroke $\ell$ at distance $b$, and let $q_{ib}=\sum_\ell X_{ib\ell}$. Independently within each block, uniformly permute the complete stroke vectors among swimmers with the same $q_{ib}$. This preserves each event size, each swimmer's degree, the degree within each block and all within-block overlaps. It imposes additional constraints on the fixed-margin ensemble of the main text.

For $G_{ib}=\{a:q_{ab}=q_{ib}\}$ let $\pi_{ib\ell}=|G_{ib}|^{-1}\sum_{a\in G_{ib}}X_{ab\ell}$. Independence between block permutations gives the exact expected number of matches
\[
 T=\sum_i\sum_{b<c}\sum_\ell X_{ib\ell}X_{ic\ell},
 \qquad
 \mathbb{E}_{\rm block}T=\sum_i\sum_{b<c}\sum_\ell \pi_{ib\ell}\pi_{ic\ell}.
\]
The number of eligible pairs is $A=\sum_i\sum_{b<c}q_{ib}q_{ic}$. Interchanging stroke and distance gives the second comparison. All expectations are computed within strata before summation.

\begin{table}[!ht]
\centering\small
\caption{Repetition across distinct distances (left) and across distinct strokes (right). Each column group uses its own conditioning rule.}
\label{tab:swblock}
\begin{tabular}{@{}llrrrrrr@{}}
\toprule
&&\multicolumn{3}{c}{Same stroke}&\multicolumn{3}{c}{Same distance}\\
\cmidrule(lr){3-5}\cmidrule(l){6-8}
Year&Sex&$A$&$T$&$\mathbb{E}T$&$A$&$T$&$\mathbb{E}T$\\\midrule
2023&F&289&242&77.1&127&80&45.9\\
2023&M&322&272&86.6&135&85&47.8\\
2024&F&257&207&70.0&121&71&43.9\\
2024&M&280&250&77.0&106&76&37.0\\
2025&F&280&226&72.5&146&92&54.0\\
2025&M&303&262&78.9&123&82&46.5\\\midrule
Total&&1731&1459&462.0&758&486&275.1\\\bottomrule
\end{tabular}
\end{table}

Among pairs spanning distances, 84.3\% shared a stroke against an expected 26.7\%. Among pairs spanning strokes, 64.1\% shared a distance against an expected 36.3\%. Both observed counts exceeded their respective expectations in each stratum. Pairs differing in both dimensions contribute to both denominators. These descriptive comparisons are dependent. The programme, entry rules and scheduling can all affect observed participation.

\clearpage
\subsection{Joint performance and the population mean}
\label{sec:swperformance}

At $\alpha=1/2$, $\gamma_*=1$, $\eta=0$ and $N_*=1000$, the observed mean $S$ lay below its conditional rank-null mean in all six strata. The conditional standard deviations ranged from 0.235 to 0.312 after rounding. We integrated over empirical threshold intervals, retaining ties. Adding the five remaining events increased $S$ for 300 of the original 2,534 swimmer-editions. Within-stratum Kendall $\tau_b$ between the two orderings ranged from 0.916 to 0.937 on the common population.

\begin{figure}[!ht]
\centering
\includegraphics[width=.97\linewidth]{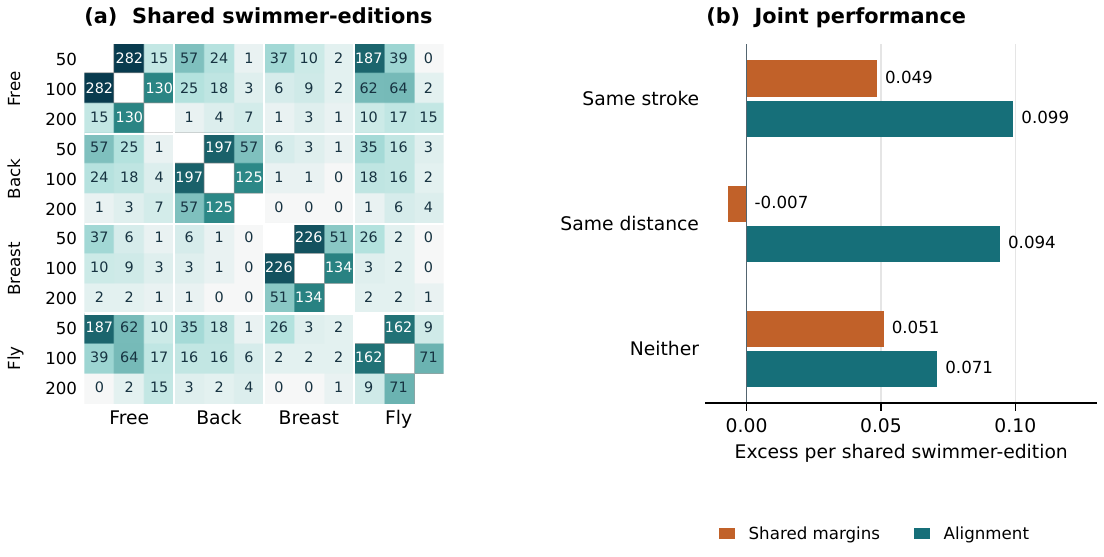}
\caption{(a) Shared swimmer-editions. Both axes order distances as 50, 100 and 200~m within each stroke. (b) The decomposition from Section~\ref{sec:cycling} summed over pairs and strata, divided by the corresponding total overlap. The shared margins contribute little on average for pairs at the same distance, despite positive alignment.}
\label{fig:swpair}
\end{figure}

\textbf{Joint permutations.} Summing the pairwise minima $H$ over the network gave 1,047.91 against 756.58 expected under independent column permutations. Restricting permutations within each event to swimmers with exactly the same set of events raised the expectation to 901.04. Each expectation sums products of the appropriate empirical survival functions integrated over thresholds. For each null and stratum, none of 4,999 joint draws reached the observed stratum total. These exploratory comparisons retain dependence between pairs and do not assume independent editions.

\textbf{A direct check for degree two.} Let $g$ group swimmers in one stratum who contested exactly the same two events. With $H_g$ the observed sum of minima and $H_{I,g}$ its expectation under random pairing within $g$, the two marginal sums are fixed. The two-event identity in the main text gives
\[
 \sum_{i\in g}\left(S_i-\mathbb{E}_{\rm profile} S_i\right)
 =-(1-\alpha)(H_g-H_{I,g}).
\]
Across 1,464 such swimmer-editions, the summed alignment was 131.486. The mean score difference was therefore $-0.04491$, ranging from $-0.04732$ to $-0.04369$ across strata. The identity fixes the sign given the alignment. It does not imply a causal effect of specialization.

\clearpage
\section{Participation, rank stability and dominance}
\label{sec:s4robust}

\subsection{How participation affects the comparison}

The primary networks in Sections S1--S3 comprise 41,330 athlete--years
and 102,767 ranked achievements. We compared athletes within each
of 34 sport, sex and year strata. Athletes may recur across years.

The overall mean score was below its conditional expectation in
33 of 34 strata. The direction varied with degree
(Fig.~4b of the main text). Skiers ranked in all four events
averaged 1.321 against an expected 1.225. For those ranked in one
event the corresponding means were 0.184 and 0.500.
In swimming the largest group consisted of athletes ranked in two
events. Their mean was 0.686 against 0.845 under unrestricted
within-event permutations. The smaller deficit of 0.045 in
Section S3 arises when permutations also preserve the score
distribution of each participation profile.

Removing TT left the 32 shared road race and cyclo-cross observations
unchanged but reduced their expected number from 84.9 to 31.1.
Riders classified only in the two road events, for instance, lost
their sole pair incidence.
\clearpage

\subsection{Sensitivity to the valuation of achievements}

We compared each ordering with the reference
$(\alpha,\gamma_*,\eta)=(0.5,1,0)$, using $N_*=1000$ throughout.
For each stratum we evaluated the Cartesian product
\[
\alpha\in\{0,0.05,\ldots,0.95\},\qquad
\gamma_*\in\{2^q:q=-2,\ldots,4\},\qquad
\eta\in\{0,0.25,0.5,0.75,1\}.
\]
Each of the 700 settings uses the same participants and ranks.
We report the median Kendall $\tau_b$ across strata for each sport
and setting. Section S4.3 also examines the top decile.
\begin{figure}[!ht]
\centering
\includegraphics[width=.90\linewidth]{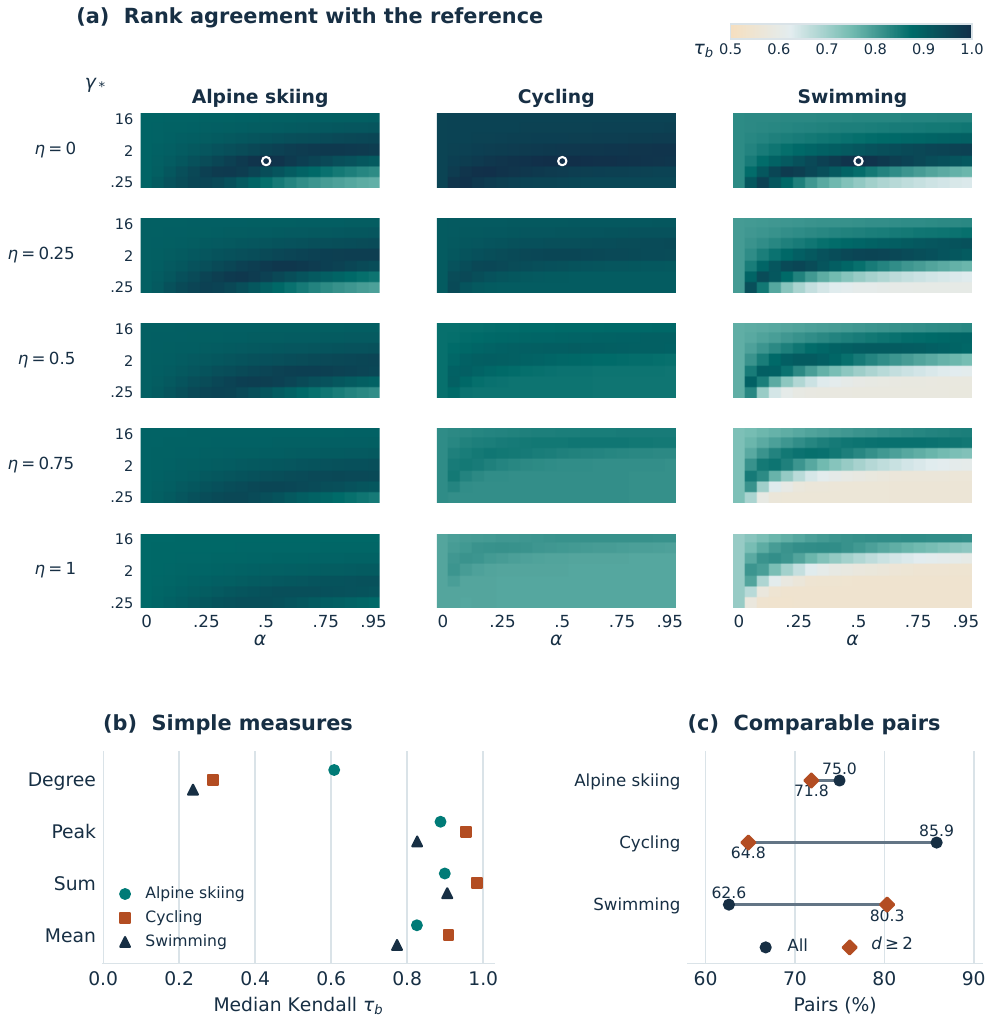}
\caption{(a) Median rank agreement. Within each map, $\alpha$ increases
to the right and $\gamma_*$ upwards. White circles mark the reference.
(b) Agreement with simple measures. (c) Pairs with a guaranteed weak
ordering over the full parameter domain, before and after requiring
both athletes to have at least two ranked achievements.}
\label{fig:s4robust}
\end{figure}

The lowest median $\tau_b$ over the grid was 0.768 in skiing,
0.782 in cycling and 0.540 in swimming. In swimming the minimum
occurred at $(0.15,0.25,1)$. At $\eta=1$, the exponent
$\gamma_*N_j/N_*$ can be small for short lists. This compresses
differences between local scores and can give participation
breadth greater influence on the ordering.
\clearpage

\subsection{Simple measures and the top decile}

For a stratum of size $n$, let $k=\lceil n/10\rceil$. Assign
membership $a_i=1$ above the cut and zero below it. Divide the
remaining places equally among those tied at the cut. For two
orderings with memberships $a_i$ and $b_i$, the retained fraction
is $k^{-1}\sum_i\min(a_i,b_i)$. This equals the usual overlap
fraction in the absence of boundary ties. We rounded log scores
to 12 decimal places before comparing them to limit numerical
tie breaking.

\begin{table}[!ht]
\centering\small
\caption{Agreement with the reference ordering. Each cell gives
the median $\tau_b$ and median percentage of the top decile retained
across strata, computed separately. Peak, sum and mean use the
observed local scores. The last row gives the minimum of each
median over the 700 settings. The two minima may occur at
different settings.}
\label{tab:s4bench}
\begin{tabular}{@{}lrr rr rr@{}}
\toprule
&\multicolumn{2}{c}{Alpine skiing}&\multicolumn{2}{c}{Cycling}&\multicolumn{2}{c}{Swimming}\\
\cmidrule(lr){2-3}\cmidrule(lr){4-5}\cmidrule(l){6-7}
Measure & $\tau_b$ & Top (\%) & $\tau_b$ & Top (\%) & $\tau_b$ & Top (\%)\\
\midrule
Degree &0.608&29.0&0.289&44.9&0.236&47.3\\
Peak &0.888&63.1&0.955&69.6&0.826&69.7\\
Sum &0.899&76.6&0.983&87.7&0.905&83.9\\
Mean &0.825&67.6&0.909&48.9&0.773&53.5\\
\midrule
Grid minimum &0.768&63.1&0.782&65.9&0.540&61.6\\
\bottomrule
\end{tabular}
\end{table}

The undiscounted sum agreed most closely with the index in all
three sports. Agreement across the whole ranking could still
conceal differences near the top. In cycling, for example,
the mean local score gave a median $\tau_b$ of 0.909 but retained
only 48.9\% of the reference top decile.

\subsection{Parameter-independent comparisons}

For each unordered pair we tested both directions of the matching
criterion in the main text. An achievement can cover another if
its losses $\ell$ and $N\ell$ are both no larger. We processed
the achievements to be covered in increasing order of $\ell$,
using the eligible unused match with the largest $N\ell$.
This choice preserves feasibility. If a feasible assignment uses
another match now and the chosen one later, the two can be
exchanged because later bounds on $\ell$ are at least as large
and the displaced match has no larger $N\ell$.

\begin{table}[!ht]
\centering\small
\caption{Within-stratum dominance. Counts are summed over strata.
Comparable pairs include mutual matches once. An athlete is
undominated if no other athlete dominates them without reciprocal
dominance. Percentages use the pair and athlete counts in each row.}
\label{tab:s4dom}
\setlength{\tabcolsep}{4pt}
\begin{tabular}{@{}llrrrrr@{}}
\toprule
Sport & Set & Athlete--years & Pairs & Comparable (\%) & Mutual & Undom. (\%)\\
\midrule
Skiing & All &33,194&95,544,934&74.99&132&29 (0.09)\\
&$d\geq2$&29,880&77,284,465&71.84&17&29 (0.10)\\
Cycling & All &5,602&740,400&85.85&98&71 (1.27)\\
&$d\geq2$&545&7,483&64.79&0&51 (9.36)\\
Swimming & All &2,534&542,871&62.61&35&25 (0.99)\\
&$d\geq2$&1,677&235,477&80.31&0&25 (1.49)\\
\bottomrule
\end{tabular}
\end{table}

The criterion gives a lower bound on the share of pairs whose
order cannot reverse. An unmatched pair may still retain its
order for all parameter values. Restricting the comparison to
$d\geq2$ reduced this bound in cycling but raised it in swimming.
The restriction selects pairs after scoring and leaves $N_j$
and all ranks unchanged.
\clearpage
\subsection{Which comparisons change in swimming?}
\label{sec:swimreversals}

The lowest median $\tau_b$ in swimming was 0.540 at
$(\alpha,\gamma_*,\eta)=(0.15,0.25,1)$. Changing only $\eta$ from
zero to one gave almost the same result (0.543). We therefore
examined how the choice of reference size affects this comparison.
This exploratory check was prompted by the grid results.

\textbf{Reference size.}
The 12 swimming lists contained between 25 and 119 athletes each.
At $\gamma_*=1$, $\eta=1$ and $N_*=1000$, the exponents applied to
the relative scores range from 0.025 to 0.119. Small exponents bring
all positive scores closer to one. An additional placing can then
outweigh a large difference in rank.

To vary the relative exponents across events while holding their
geometric mean at one, we also set
$N_*=G=(\prod_{j=1}^{12}N_j)^{1/12}$ separately in each stratum.
Here $G$ ranged from 48.7 to 65.7. Both choices give the same
reference ranking at $\eta=0$. At other values of $\eta$, changing
$N_*$ rescales all exponents by a common factor and is equivalent
to changing $\gamma_*$.

\begin{table}[!ht]
\centering\small
\caption{Median Kendall $\tau_b$ relative to the reference ranking
across the six swimming strata, with $\alpha=0.5$ and $\gamma_*=1$.
Only the first row belongs to the original grid.}
\label{tab:swimscale}
\begin{tabular}{@{}lrrrrr@{}}
\toprule
Reference size & $\eta=0$ & $0.25$ & $0.50$ & $0.75$ & $1$\\
\midrule
$N_*=1000$ & 1.000 & 0.865 & 0.703 & 0.589 & 0.543\\
$N_*=G$    & 1.000 & 0.953 & 0.905 & 0.861 & 0.819\\
\bottomrule
\end{tabular}
\end{table}

\textbf{Pairwise reversals.}
We counted a reversal when $(S_a^{\rm ref}-S_b^{\rm ref})(S_a-S_b)<0$.
Pairs tied in either ranking remain in the denominator and contribute
no reversal. We pooled counts within the six strata, comparing no
athletes across strata. Degree refers to the 12 events selected here.

\begin{table}[!ht]
\centering\small
\caption{Percentage of pairs reversing order relative to the reference.
The first column of percentages uses the setting with the lowest
median $\tau_b$ on the grid. The last two use $\eta=1$ in
Table~\ref{tab:swimscale}.}
\label{tab:swimreversals}
\begin{tabular}{@{}lrrrr@{}}
\toprule
Ranked events per swimmer & Pairs & Grid minimum & $N_*=1000$ & $N_*=G$\\
\midrule
One each & 63,391 & 9.71 & 9.71 & 9.71\\
One vs. two or more & 244,003 & 39.35 & 39.27 & 9.93\\
Two or more each & 235,477 & 9.78 & 9.57 & 8.01\\
\midrule
All pairs & 542,871 & 23.06 & 22.94 & 9.07\\
\bottomrule
\end{tabular}
\end{table}

The choice of scale mattered most when only one swimmer had
multiple placings. For two swimmers ranked in one event each,
a common positive rescaling of the exponents preserves their
order at fixed $\eta$. This explains the identical first-row
percentages. None of the pairs certified by the dominance
criterion reversed order in any of these comparisons.

The matching criterion certified 38.34\% of the mixed pairs in
swimming (93,552 of 244,003), compared with 87.74\% in skiing
and 68.38\% in cycling. Failure to certify a pair leaves its
ordering unresolved. The reversal rates in Table~\ref{tab:swimreversals}
measure changes actually observed at the specified settings.